# Climate- and population-attributable change in global urban tropical cyclone exposure risk

Victoria D. Lynch[1*], Nathan Sparks[2], Lingke Jiang[1], Majd Abid[1], Ralf Toumi[2], Robbie M. Parks[1]

[1]Department of Environmental Health Sciences, Mailman School of Public Health, Columbia University, New York, New York, USA

[2]Department of Physics, Imperial College London, London, UK

*Victoria D. Lynch. Email: vdl2103@cumc.columbia.edu

# Abstract

Tropical cyclones devastate cities worldwide, with increased exposure driven by changes in population growth and tropical cyclone intensification due to climate change. Assessing risk attributable to each of these components is essential for climate policy, litigation, and adaptation but has not been possible to date. Here, we developed a novel and validated global tropical cyclone dataset to estimate previously unquantified population- and climate change-attributable change in average annual risk of exposure to category 1+ (≥64 knots), category 3+ (≥96 knots), and 5+ (≥137 knots) tropical cyclones from 1980 to 2020 by city and subnational district. Climate drove a greater proportion of exposure risk as tropical cyclone severity increased and among inland cities and states while population drove exposure in all megacities except for Tokyo, Japan. Exposure attribution varied among cities even within the same state, country, or territory, demonstrating the importance of geographically granular analyses that reflect demographic shifts.

Tropical cyclones, including powerful hurricanes and typhoons, jeopardize global economic and social stability[1–3] and public health[4–6]. Insufficient, and often inequitable, recovery efforts have led to political and social upheaval[7], and transformative demographic shifts among cities[8–10].

Population growth and large scale climate change from the late $20^{th}$ century onward have increased global tropical cyclone exposure[11–13]. Loss and damage policy, a crucial component of historical climate change restitution[14–16], requires rigorous delineation of these drivers of increased exposure as climate liability litigation relies on attributing responsibility for the adverse effects of climate change to contributing actors[17]. A global assessment of the separate drivers of increasing tropical cyclone exposure risk by city and subnational district is therefore essential.

Existing analyses of global tropical cyclone exposure risk rely exclusively upon the historical record[11,13,18], which may not accurately reflect annual risk of exposure due to the rarity of tropical cyclones in a given specific location. Our tropical cyclone dataset overcomes this limitation by generating 10,000 realizations of each study year to reveal the underlying annual risk of exposure, and is constrained by observed thermodynamic conditions in each year so any change over time is solely due to changes in sea surface temperature, temperature, and humidity profiles[19]. Thus, we are able to distinguish climate-attributable changes in exposure risk that have arisen from more tropical cyclones intensifying to higher windspeeds[20], making landfall[21], and/or growing in size[22]. We calculate the change in the annual average number of people potentially exposed (hereafter ‘average annual exposure risk’) from 1980 to 2020, a pivotal span of time in terms of anthropogenic climate change[12].

## Results

Interactive results relevant to all figures and tables are available via the online interactive data visualization. All changes in average annual exposure risk refer to increases or decreases that are clear of the null.

### *Overall change in exposure risk among cities globally and by country or territory*

Globally, from 1980 to 2020, the average annual exposure risk to Cat1+ tropical cyclones in cities increased by 119.4% (95% Confidence Interval [CI]:116.3%,122.8%) from 33,181,070 (95%CI:32,803,670, 33,592,150) people in 1980 to 72,792,610 (95%CI:71,936,260, 73,689,460) people in 2020 (Fig.1a, Table 1, Extended Data Table 1). Cat 1+ exposure risk increased in 2,213 of 2,570 (86.1%) exposed cities; among those with decreased exposure risk, 41 of the 43 cities experienced population loss from 1980 to 2020 (Extended Data Table 2). For Cat 1+, 31,818,590 (95%CI:30,843,590, 32,709,660) of the global 39,642,840 (95%CI:38,687,310, 40,650,370) person increase in exposure risk occurred in Western Pacific basin cities (e.g., Guangzhou, Mainland China and Manila, Philippines top two by absolute increase) while the largest relative increase (128.1%;95%CI:116.8%, 139.9%) occurred in Eastern Pacific basin cities (e.g., Los Cabos and Puerto Vallarta, Mexico) (Extended Data Table 1).

For Cat1+ cities aggregated by country or territory, Mainland China had the largest absolute increase in average annual exposure risk (+18,025,530;95%CI:17,353,720, 18,622,640) (Fig. 1b; Extended Data Table 3). In Mainland China, 408 of 464 exposed cities had increased exposure risk and 31 cities (e.g., Guangzhou and Jieyang top two by increased exposure risk) had 2020 exposure risk of more than 100,000 people (online material). Three of the next four countries or territories with the greatest aggregated exposure risk were in the Western Pacific basin where most cities had increased exposure risk: 88 of 90 (97.8%) cities in the Philippines

(+7,299,490;95%CI:6,936,610, 7,647,880), 12 of 21 (57.1%) cities in Taiwan (+2,963,780 95%CI:2,738,310, 3,182,830), and 72 of 104 cities (69.2%) in Japan (+2,240,760 95%CI:1,884,020, 2,596,440). Nine cities in Japan (e.g., Tokyo, Nagoya) and eight in Taiwan (e.g., Taipei, Kaohsiung) had exposure risk of more than 100,000 people in 2020 while 11 cities in Japan (e.g., Wakayama, Isahaya) and five in Taiwan (e.g., Pingtung City, Nantou City) had decreased exposure risk driven entirely by population loss (online material). The countries and territories with greatest aggregated exposure risk among cities in the other most-exposed basins were India (+2,603,080; 95%CI:2,374,950, 2,845,800) in the Northern Indian basin with increases in 587 of 666 (88.1%; e.g., Chennai, Kolkata) cities, Mexico (+1,035,460;95%CI:952,080, 1,116,920) in the Eastern Pacific basin with increases in 141 of 145 (97.2%; e.g., Guadalajara, Cancún) cities, and the United States (+914,650;95%CI:844,750, 987,250) in the North Atlantic basin with increases in 78 of 85 (91.8%; e.g., Miami, Houston) cities.

For Cat1+, the largest relative average annual exposure risk increase occurred in Oman (1,042.3%;95%CI:850.1%, 1,287.6%) where all 10 exposed cities (e.g., Sudh and Salalah top two by relative increase) had increased exposure risk from 2,080 (95%CI:1,810, 2,410) people in 1980 to 23,730 (95%CI:20,570, 27,120) people in 2020 (Fig. 1c, Extended Data Table 3). The second- and ninth-largest relative exposure risk increases worldwide also occurred in cities on the Arabian Peninsula in the United Arab Emirates (772.5%;95%CI:413.7%, 1,295.3%; e.g., Dubai, Green Community West) and Yemen (401.1%;95%CI:224.2%, 672.3%; e.g., Hafoon, Aden), respectively.

Globally, from 1980 to 2020, average annual exposure risk to Cat3+ tropical cyclones in cities increased by 162.3% (95%CI:154.1%, 170.3%) from 3,969,850 (95%CI:3,877,290, 4,070,180)

people in 1980 to 10,408,990 (95%CI:10,157,090, 10,651,330) people in 2020 (Fig.1d, Table 1, Extended Data Table 1). Cat 3+ tropical cyclone exposure risk increased in 1,173 of 1,354 (86.6%) exposed cities; all three cities with decreased exposure risk (Ponce, Puerto Rico; Banyuwangi, Indonesia; Pingtung City) experienced population loss from 1980 to 2020 (Extended Data Table 2). For Cat3+, 5,053,330 (95%CI:4,789,200, 5,299,950) of the global 6,436,560 (95%CI:6,170,820, 6,737,760) person increase in exposure risk occurred in Western Pacific basin cities (e.g., Manila and Guangzhou top two by increase), which also had the largest relative increase (175.3%;95%CI:165.0%, 185.2%; e.g., Zamboanga City, Philippines; Huangdao, Mainland China) (Extended Data Table 1).

For Cat3+ cities aggregated by country or territory, Mainland China (+2,299,690;95%CI:2,138,190, 2,474,090) had the largest absolute increase in average annual exposure risk and was the most-exposed country in 2020 (Fig.1e, Extended Data Table 3). In Mainland China, 218 of 231 exposed cities had increased exposure risk and three cities (Guangzhou, Hong Kong, and Jieyang) had a 2020 exposure risk of more than 100,000 people (online material). Consistent with Cat1+, three of the next four countries or territories with the greatest aggregated exposure risk were in the Western Pacific basin and most of their cities had increased exposure risk: 83 of 85 (97.6%) cities in the Philippines (+1,624,710;95%CI:1,485,130, 1,766,740), 17 of 20 (85.0%) cities in Taiwan (+633,970;95%CI:560,330, 705,180), and 68 of 90 (75.5%) cities in Japan (+326,400;95%CI:261,050, 393,630). Three cities in the Philippines (Manila, Cebu City, and San Fernando) and Taiwan (Taipei, Kaohsiung, and Taichung) had a 2020 exposure risk of more than 100,000 people, while one city in Taiwan (Pingtung City) had decreased exposure risk due to population loss. The countries and territories with greatest aggregated exposure risk among cities in the other most-exposed basins were India

(+495,410;95%CI:418,080, 569,750) with increases in 308 of 345 (89.3%; e.g., Chennai, Mumbai) cities, Mexico (+187,530;95%CI:172,860, 203,550) with increases in 78 of 85 (91.8%; e.g., Cancún, Acapulco) cities, and the United States (+172,880;95%CI:152,160, 193,500) with increases in 45 of 54 (83.3%; e.g., Houston, Miami) cities.

For Cat3+ tropical cyclones, the largest relative average annual exposure risk increase occurred in Oman (1,650.3%; 95%CI:1,138%, 2,432.6%) where all seven exposed cities (e.g., again Sudh and Salalah again top two by relative increase) had increased exposure risk from an exposure risk of 470 (95%CI:340, 610) in 1980 to 8,170 (95%CI:6,230, 10,190) in 2020 (Fig. 1f, Extended Data Table 3). The other largest relative exposure risk increases occurred in areas where Cat3+ exposure has historically been rare including Mayotte (793.3%;95%CI:585%, 1,080%; entirely in Mamoudzou, the capital city) and 10 cities in Madagascar (469.9%;95%CI:346.9%, 652.9%; e.g., Andoany and Farafangana) in the South Indian basin; and nine cities in Guatemala (378.7%;95%CI:155%, 826.3%; e.g., Chimaltenango, Quetzaltenango) and seven cities in Honduras (333.9%;95%CI:214.9%, 503.5%; e.g., Barrio El Centro, Villanueva) in the Eastern Pacific basin.

For Cat5+ tropical cyclones, results are reported in an equivalent format in the supplementary information (Supplementary text; Extended Data Figures 1a-c).

### *Climate- and population-attributable change in exposure risk in cities*

Globally, 2,570 cities with a 2020 population of 1,496,680,323 and 1,354 cities with a 2020 population of 1,048,800,580 had Cat1+ and Cat3+ average annual risk exposure, respectively, concentrated in North Indian, Western Pacific, and North Atlantic cities (Table 1). Increased exposure risk was 4.6 times (95%CrI:4.6, 4.6) for Cat1+, 4.3 times (95%CrI:4.3, 4.3) for Cat3+, and 1.8 times (95%CrI:1.8, 1.8) for Cat5+ more population- than climate-attributable (Extended Data Table 4). Across all cities, the increase in exposure risk to Cat1+ was 2.6 times (95%CrI:2.6, 2.6) more population-attributable than Cat5+. Basin-specific comparisons are reported in the supplementary information (Supplementary text).

By basin, in the Western Pacific climate was the primary driver — responsible for ≥50% of the total increase in average annual exposure risk — for Cat1+ exposure risk in 132 (13.9%; e.g., Nagoya, Japan and Busan, South Korea top two by exposure risk increase) and a partial driver — responsible for any of the total increase clear of the null — in 506 (53.1%; e.g., Guangzhou; Manila) of 953 exposed cities; climate was the primary driver for increased Cat3+ exposure in 109 (20.1%; Tokyo; Tainan, Taiwan) and a partial driver in 335 (61.7%; e.g., Manila, Guangzhou) of 543 exposed cities (Fig. 3a). In the North Indian basin climate was the primary driver in four (0.4%; e.g., Paramakkudi and Sivaganga, India) and a partial driver in 22 (2.3%; e.g., Paradip and Vizianagaram, India) of 963 exposed cities; for Cat3+, climate was the primary driver in four (0.8%; e.g., Jaffna, Sri Lanka; Virudhunagar, India) and a partial driver in 37 (7.6%; e.g., Kolkata; Karachi, Pakistan) of 484 exposed cities (Fig. 3b). In the North Atlantic basin climate was the primary driver in 30 (11.4%; e.g., Havana, Cuba; Boston, USA) and a partial driver in 75 (28.5%; e.g., Miami; Santo Domingo, Dominican Republic) of 263 exposed cities; for Cat3+, climate was the primary driver in 17 (11.5 %; e.g., New Orleans, USA; Santa Clara, Cuba) and a partial driver in 38 (25.7%; e.g., Houston; Miami) of 148 exposed cities (Fig. 3c). In the Eastern Pacific basin climate was never the primary driver and a partial driver in five (2.7%; e.g., Cuernavaca and Cuautla, Mexico) of 188 exposed cities; for Cat3+, climate was the primary driver in two (2.0%; San Salvador and Usulután, El Salvador) and a partial driver in 13 (12.7%; e.g., Cancún and Lázaro

Cárdenas, Mexico) of 102 exposed cities (Fig. 3d). In the South Indian basin climate was never the primary driver and a partial driver in one (0.5%; Mocuba, Mozambique) of 180 exposed cities; for Cat3+, climate was the primary driver in two (2.9%; Maganja, Mozambique; Waingapu, Indonesia) and a partial driver in seven (10.3%; e.g., Port Louis, Mauritius; Le Tampon, Réunion) of 68 exposed cities (Fig. 3e). In the South Pacific basin climate was never the primary driver and a partial driver in 7 (30.4%; e.g., Perth, Australia; Auckland, New Zealand) of 23 exposed cities; for Cat3+, climate did not drive exposure (Fig. 3f).

In 24 cities for Cat1+ (e.g., Takasaki and Hiroshima, Japan top two by climate-attributable exposure risk increase) and 32 cities for Cat3+ (e.g., Yuanlin City and Hualien, Taiwan) the overall increase in average annual exposure risk was entirely climate-attributable, more than offsetting population loss; all were in the Western Pacific basin except for Bridgetown, Barbados (+1,260;95%CI:280, 2,290 for Cat1+) (Fig. 2, Extended Data Table 2). In an additional 57 cities for Cat1+ (e.g., Hamamatsu and Kofu, Japan) and 19 cities for Cat3+ (e.g., New Orleans; Pingtung City), climate-attributable exposure risk increased despite unchanged or decreased overall city-level exposure risk due to population loss. Among these cities, 74.1% (60/81) for Cat1+ (e.g., Nantou City and Yilan City, Taiwan) and 67.4% (29/43; e.g., Nantou City; Xiapu, Mainland China) for Cat3+ were small urban areas[23] (population under 200,000) and most were in the Western Pacific.

Climate-attributable Cat1+ increased average annual exposure risk in 41 cities (e.g., Vizianagaram, Jaffna top two by climate-attributable exposure risk increase) in countries that had no climate-attributable change in exposure risk (Extended Data Table 5; online material). Among these cities, 65.9% (27/41; e.g., Sibu, Malaysia; Mocuba) were small urban areas from all tropical cyclone basins, and 39.0% (16/41; e.g., Vizianagaram; Paradip) were in India. Climate-attributable Cat3+ increased exposure risk in 24 cities (e.g., Da Nang and Hue, Vietnam) experienced in countries that had no climate-attributable change (Extended Data Table 6; online material). Fourteen of these cities were between the mid and southeastern coast of Vietnam including Da Nang and four smaller cities (e.g., Tam Ky, Hoi An) within 100 miles of this major metropolitan area (combined 2020 population of 1,933,530).

For Cat5+ tropical cyclones, city-level results are reported in an equivalent format in the supplementary information (Supplementary text, Extended Data Figure 2).

### *North America*

For Cat1+, four districts (states) – Florida, USA (+802,500; 95%CI:736,160, 870,270), Texas, USA (+297,560; 95%CI:263,020, 337,390), Jalisco, Mexico (+229,700; 95%CI:199,770, 263,310), and Santo Domingo, Dominican Republic (+169,460; 95%CI:149,920, 187,830) – comprised 31.4% of the total annual average exposure risk increase in North American cities (Fig. 3a, Extended Data Table 7). Exposure risk was partially climate-attributable in Florida cities, including Miami (14.5%; 95%CI:7.3%, 21.5%) the most-exposed city in North America, but otherwise population drove exposure risk in these rapidly growing major metropolitan areas. Houston, Texas was the second most-exposed city (+202,770; 95%CI:176,450, 230,440) and had the highest percent population-attributable exposure risk increase (95.0%; 95%CI:88.8%, 99.5%) among metropolitan areas; climate drove increases, however, in proximate smaller cities with low population growth including Beaumont and Port Arthur, Texas, and Lake Charles, Louisiana.

Climate was the primary driver of Cat1+ average annual exposure risk in South Caribbean, Jamaican, and Cuban cities, which had less population growth from 1980 to 2020 compared to major metropolitan areas in the United States and Mexico (Fig. 3b). Havana, Cuba, had the fourth-highest exposure risk in 2020 (205,690; 95%CI:193,410, 217,590) despite having the $407^{th}$-lowest (of 427 cities) percent change in population. In the Caribbean, May Pen, Jamaica, Bridgetown, Barbados, and Fort-de-France, Martinique, experienced increased climate-attributable exposure risk despite population loss. A 17.8% decline in population between 1980 and 2020[27] led to decreased exposure risk in New Orleans even with increased Cat1+ climate-attributable exposure risk. Climate also drove increases in the United States where tropical cyclone exposure was historically rare, including interior districts (e.g., West Virginia and Arkansas, which lack large cities) and in New England.

For Cat3+, increased average annual exposure risk was more climate-attributable compared to Cat1+ for cities (Kolmogorov-Smirnov [KS] $D = 0.23$, $p < 0.01$) and states (KS $D = 0.25$, $p < 0.01$); climate was the primary driver for Cat3+ exposure risk in 38 of 248 cities (15.3%) and 46 of 240 (19.2%) states (Fig. 3c, Extended Data Figure 3). Climate drove exposure risk among inland Mexican cities with little or no exposure risk in 1980 (e.g., Mexico City with 72.2% [95%CI:0.2%, 100%], Puebla with 41% [95%CI:8.1%, 70.8%] climate-attributable increases), and among coastal cities in southern Central America where Cat3+ exposure risk has been rare. Ponce and New Orleans, cities with histories of destructive tropical cyclones and the only Cat3+ cities with population loss, experienced increased climate-attributable exposure risk that was entirely offset by decreased population-attributable exposure risk (Fig. 3d).

### *East Asia*

In the Philippines, 59.7% of urban Cat1+ increased average annual exposure risk occurred in Manila, a megacity — defined as cities with over ten million inhabitants — with a world-leading exposure risk of 7,574,830 (95%CI:7,341,610, 7,804,490) people in 2020; climate drove a small proportion (4.1%;95%CI:0.6%, 7.4%) of the change (Fig. 4a). Cat3+ increased exposure risk was more climate-attributable than Cat1+ in Philippine cities including in Manila (11.7%; 95%CI:5.3%, 17.6%), which had both the greatest global exposure risk in 2020 and increase since 1980 (Fig. 4b). By district (province), Cat1+ and Cat3+ exposure risk only decreased in the Autonomous Region in Muslim Mindanao where climate-attributable increases were entirely offset by population loss.

In Mainland China, 40.9% of urban Cat1+ increased average annual exposure risk occurred in megacities Guangzhou (+6,471,800; 95%CI:6,147,540, 6,797,080) and Shanghai (+897,870; 95%CI:795,310, 1,004,480), primarily driven by population growth (Fig. 4c). Climate drove a greater proportion of increased exposure risk among inland cities and districts (provinces), and in smaller coastal cities north of Jieyang or Shanghai where population size was flat or decreasing. Cat3+ increased exposure risk was more climate-attributable, including in Hong Kong (36.5%; 95%CI:24.4%, 45.5%) at the mouth of the Pearl River Delta (Fig. 4d). Cat3+ exposure risk was primarily climate-attributable in smaller coastal cities where tropical cyclones of this magnitude were relatively rare.

In Taiwan, 69.5% of urban Cat1+ increased average annual exposure risk occurred in Taipei (+2,963,780; 95%CI:2,738,310, 3,182,830), 10.0% (95%CI:5.8%, 14%) of which was climate-attributable (Fig. 4e). Five of the 21 Taiwanese cities experienced decreased Cat1+ exposure risk that was entirely driven by population loss as climate-attributable exposure increased. For Cat3+,

Taipei had the third-highest exposure risk globally in 2020 (649,540; 95%CI:606,000, 693,360) with 22.1% (95%CI:14.6%, 28.4%) of the increase driven by climate (Fig. 4f). Every city and district experienced climate-attributable increased exposure risk for Cat1+ and Cat3+; the proportion driven by climate reflected concentrated urbanization in Taipei, Taichung, and Kaohsiung, and flat or declining population in smaller cities and more rural districts.

In Japan, 60.9% of urban Cat1+ increased average annual exposure risk occurred in Tokyo (+1,364,010; 95%CI:1,124,170, 1,599,610), a megacity with the fourth-largest global increase, 44.0% (95%CI:33.6%, 51.9%) was climate-attributable (Fig. 4g). Of the 92 cities with climate-attributable increased exposure risk, 39 were primarily climate-driven including Takasaki, Hiroshima, and Mishima, which had entirely climate-attributable increases of over 10,000 people. For Cat3+, 52 of the 68 Japanese cities with exposure risk had primarily climate-attributable increases including Tokyo with a 173,330 (95%CI:119,800, 223,750) person increase of which 65.1% (95%CI:52.5%, 73.4%) was climate-attributable; in 24 of these cities, population-attributable exposure risk decreased (Fig. 4h).

## Discussion

We found that climate change has driven increased global urban tropical cyclone exposure risk in addition to population growth in the late $20^{th}$ and early $21^{st}$ centuries. Climate drove a greater proportion of exposure risk to more severe tropical cyclones, in North Atlantic basin cities, and among inland cities or those with relatively new exposure. The largest absolute exposure risk increases occurred in megacities in the Western Pacific and North Indian basins driven by population growth.

Climate change led to greater exposure risk in cities with little or no historical exposure (e.g., inland districts in Mainland China, India, and the United States) and to more severe exposure risk in places already prone to tropical cyclones (e.g., Philippines, Taiwan, Caribbean islands). This increased exposure risk driven by climate was entirely attributable to tropical cyclone intensification from 1980 to 2020 as our tropical cyclone dataset prohibits more frequent tropical cyclogenesis over time[19]; this is consistent with findings that tropical cyclone frequency is relatively constant[24], or slightly decreasing[25,26]. Thus, while the overall number of tropical cyclones was unchanged, a greater number intensified to higher windspeeds[20], made landfall[21], and/or grew in size[22]. This relatively new, or newly severe, climate-attributable exposure may serve as the basis for compensatory claims in climate liability litigation[27].

In Mainland China, India, and the United States, we observed climate-attributable increased exposure risk in interior districts and cities that historically had been too far inland for exposure; many of these districts adjoin urban coastal areas where population-attributable risk would have obscured inland climate-attributable exposure in a national analysis. These regions may be particularly vulnerable if they lack the communal knowledge and emergency response systems prevalent in places with regular tropical cyclone exposure. This was the case, for example, during Hurricane Helene in the United States in 2024 where most fatalities occurred among inland communities with limited prior hurricane experience and aging infrastructure[28]. Communities in previously unexposed area may have distinct loss and damage claims as their change in exposure is entirely due to the climate-driven intensification.

Most loss and damage cases thus far have been brought by cities or districts against industries and government agencies that have enabled fossil fuel production[29]. Specifically, the majority of claims seeking compensation for climate-related harm have been brought in cities (e.g., City of Chicago v. BP, Municipality of San Juan v. ExxonMobil) and states (e.g., State of Hawai’i v. BP, State of Maine v. BP p.l.c.) in the United States and its territories[29,30]. As of 2026, loss and damage litigation outside of the United States, however, has been brought by individual claimants against fossil fuel producers for damages related to particular events attributed to climate change [30] (e.g., Filipino Super Typhoon Odette survivors v. Shell)[31]. These cases depend on first attributing the impact of climate change on tropical cyclone intensity[32] and establishing the specific harms caused by climate change that endanger public health and economic stability[17]; by isolating climate-attributable exposure increases independent of population trends — particularly at the district and city level — our findings provide the climate-attribution component necessary and critical for this work.

Cities that experienced greater exposure risk to Cat3+ and Cat5+ tropical cyclones entirely driven by climate, given decreased population-attributable exposure, provide insight into the future of climate liability litigation and adaptation under the loss and damage framework. After Hurricane Katrina in 2005, New Orleans in the United States experienced substantial population loss, which as of 2026 it has not yet recovered[33]. Adequate compensatory damages would have to account for the profound economic and social loss to a city in addition to the costs of those forced to relocate[27]. In rural Taiwan, meanwhile, climate-attributable exposure has increased in districts that have experienced population loss due to urbanization; government efforts to incentive rural regeneration have been troubled by climate change-related extreme precipitation[34]. Both cases demonstrate that instituting planned relocation to avert future harm may be a necessary component of adaptation efforts and may raise the threshold of when loss and damage occur.

The largest absolute increases in exposure risk from 1980 to 2020 occurred among mega-cities in the Western Pacific and North Indian basis, primarily driven by population increases. Though associated with less severe hazards, Cat1+ tropical cyclone exposure can still have a devastating effect on unprepared communities. Many mega-cities have grown in large part due to urbanization[35] characterized by informal housing; communities living in these areas are at particular risk of homelessness, injury, and loss of livelihood after tropical cyclones. Cyclone Amphan in 2020, for example, forced the evacuation of tens of millions of people from coastal cities in India, Sri Lanka, and Bangladesh, where 55% of urban residents live in informal housing; tropical cyclones of this magnitude have been extremely rare events in this region[36]. Adaptation efforts ranging from emergency preparedness to planned relocation must contend with the continued growth of these mega-cities given economic trends toward urbanization.

Our approach overcomes many of the biases and errors that may accrue in statistical simulations of tropical cyclones from genesis[19]. Nevertheless, this study has several limitations. First, the IRIS dataset is based on the observation period from 1980 to 2021, which does not necessarily capture multidecadal variation of the Earth’s climate before 1980; focusing on average exposure post-1980, however, is consistent with our focus on anthropogenic climate change. Second, the model does not account for any shift in the point of lifetime maximum intensity for tropical cyclones although it is not clear to what extent regional or basin shift are due to anthropogenic or decadal fluctuations[37]. Third, the model does not allow for the number of tropical cyclones to change over time, which may lead to an underestimate in basins where tropical cyclone frequency has increased or conversely, overestimations in basins where frequency has decreased. Modeling trends in the frequency of cyclogenesis was not a component of this study as we focused on isolating climate change-attributable changes due to thermodynamic conditions. Fourth, our analysis relies upon gridded population data that may be less accurate in areas with conflict, disputed territories, and/or those experiencing refugee-attributable population changes[38]. This is also likely to underestimate population in rural areas, though this would lead to an underestimation of tropical cyclone exposure[39].

Our work found that climate change and population growth drove increased tropical cyclone exposure risk and that climate drove a greater proportion of exposure risk as tropical cyclone severity increased. Exposure attribution varied among cities and districts within the same country or territory, demonstrating the importance of granular assessments for future loss and damage, and adaptation, efforts.

# References

1. Shultz, J. M., Russell, J. & Espinel, Z. Epidemiology of Tropical Cyclones: The Dynamics of Disaster, Disease, and Development. *Epidemiologic Reviews* **27**, 21–35 (2005).
2. Weinkle, J. *et al.* Normalized hurricane damage in the continental United States 1900–2017. *Nat Sustain* **1**, 808–813 (2018).
3. Anttila-Hughes, J. K. & Hsiang, S. M. Destruction, Disinvestment, and Death: Economic and Human Losses Following Environmental Disaster. *SSRN Journal* https://doi.org/10.2139/ssrn.2220501 (2013) doi:10.2139/ssrn.2220501.
4. Parks, R. M. *et al.* Short-term excess mortality following tropical cyclones in the United States. *Science advances* **9**, eadg6633 (2023).
5. Young, R. & Hsiang, S. Mortality caused by tropical cyclones in the United States. *Nature* **635**, 121–128 (2024).
6. Parks, R. M. *et al.* Association of tropical cyclones with county-level mortality in the US. *JAMA* **327**, 946–955 (2022).
7. Xu, J., Wang, Z., Shen, F., Ouyang, C. & Tu, Y. Natural disasters and social conflict: A systematic literature review. *International Journal of Disaster Risk Reduction* **17**, 38–48 (2016).
8. Mustak, Sk. Climate Change and Disaster-Induced Displacement in the Global South: A Review. in *Climate Change, Disaster and Adaptations* (eds Siddiqui, A. R. & Sahay, A.) 107–120 (Springer International Publishing, Cham, 2022). doi:10.1007/978-3-030-91010-5_9.
9. Park, G. & Franklin, R. The changing demography of hurricane at-risk areas in the United States (1970–2018). *Population Space and Place* **29**, e2685 (2023).

10. Ahsan, M. M. & Özbek, N. Policy considerations on hurricane induced human displacement: Lessons from Cyclone Sidr and Hurricane Katrina. *Tropical Cyclone Research and Review* **11**, 120–130 (2022).

11. Jing, R. *et al.* Global population profile of tropical cyclone exposure from 2002 to 2019. *Nature* **626**, 549–554 (2024).

12. Intergovernmental Panel On Climate Change (Ipcc). *Climate Change 2021 – The Physical Science Basis: Working Group I Contribution to the Sixth Assessment Report of the Intergovernmental Panel on Climate Change*. (Cambridge University Press, 2023). doi:10.1017/9781009157896.

13. Peduzzi, P. *et al.* Global trends in tropical cyclone risk. *Nature Clim Change* **2**, 289–294 (2012).

14. Amini, A. *et al.* THE PARIS AGREEMENT’S APPROACH TOWARD CLIMATE CHANGE LOSS AND DAMAGE. *World Affairs* **186**, 46–80 (2023).

15. UNFCCC. Report of the Conference of the Parties on its Nineteenth Session, held in Warsaw from 11 to 23 November 2013. in *United Nations Framework Convention on Climate Change* (2014).

16. Foster, C. E. The 2025 International Court of Justice Advisory Opinion on Obligations of States in respect of Climate Change. *International & Comparative Law Quarterly* 1–35 (2025).

17. Callahan, C. W. & Mankin, J. S. Carbon majors and the scientific case for climate liability. *Nature* **640**, 893–901 (2025).

18. Geiger, T., Frieler, K. & Bresch, D. N. A global historical data set of tropical cyclone exposure (TCE-DAT). *Earth System Science Data* **10**, 185–194 (2018).

19. Sparks, N. & Toumi, R. The Imperial college storm model (IRIS) dataset. *Scientific data* **11**, 424 (2024).
20. Knutson, T. *et al.* Tropical cyclones and climate change assessment: Part II: Projected response to anthropogenic warming. *Bulletin of the American Meteorological Society* **101**, E303–E322 (2020).
21. Wang, S. & Toumi, R. Recent migration of tropical cyclones toward coasts. *Science* **371**, 514–517 (2021).
22. Wang, S. & Toumi, R. An analytic model of the tropical cyclone outer size. *npj Clim Atmos Sci* **5**, 46 (2022).
23. Data, O. Urban population by city size. (2018).
24. Sobel, A. H. *et al.* Tropical Cyclone Frequency. *Earth’s Future* **9**, e2021EF002275 (2021).
25. Chand, S. S. *et al.* Declining tropical cyclone frequency under global warming. *Nat. Clim. Chang.* **12**, 655–661 (2022).
26. Zhao, H. *et al.* Decreasing global tropical cyclone frequency in CMIP6 historical simulations. *Sci. Adv.* **10**, eadl2142 (2024).
27. Page, E. A. & Heyward, C. Compensating for Climate Change Loss and Damage. *Political Studies* **65**, 356–372 (2017).
28. Meng, S., Wang, W. & Zhang, K. Beyond wind and rainfall: insights into Hurricane Helene fatalities with the National Risk Index. *npj Nat. Hazards* **2**, 38 (2025).
29. Setzer, J. & Higham, C. *Global Trends in Climate Change Litigation: 2025 Snapshot*. https://eprints.lse.ac.uk/128892/ (2025) doi:10.21953/LSE.LH46LE9Y8SGI.
30. Majekolagbe, A. & Seck, S. L. Carbon majors litigation: what prospects for litigation against investors? in *Human Rights and Investment Law for Climate Change* (eds Romera, B. M.,

Nordlander, L., Monti, A. & Rytter, J. E.) 107–132 (Edward Elgar Publishing, 2025). doi:10.4337/9781035310098.00014.

31. Yusuf Khan. Philippines typhoon survivors sue Shell over its role in climate change. *The Wall Street Journal* (2025).

32. Sparks, N. & Toumi, R. Climate change attribution of Typhoon Haiyan with the Imperial College Storm Model. *Atmospheric Science Letters* **26**, e1285 (2025).

33. Federal Reserve Bank of St. Louis. Resident Population in Orleans Parish, LA (LAORLE0POP).

34. Lai, C.-H. *et al.* Risk Perception and Adaptation of Climate Change: An Assessment of Community Resilience in Rural Taiwan. *Sustainability* **13**, 3651 (2021).

35. Sadya, I., Villarini, G. & Amorim, R. Chapter 3 - Tropical cyclones and urbanization. in *Tropical Cyclones and Associated Impacts* (eds Villarini, G., Vecchi, G. A. & Scoccimarro, E.) 55–77 (Elsevier, 2025). doi:https://doi.org/10.1016/B978-0-323-95390-0.00003-0.

36. Remmits, F. & Birkman, L. *The Face of Climate Insecurity: A Surge of Tropical Storms Strike Megacities in Asia and the Pacific*. (JSTOR, 2022).

37. Kossin, J. P., Emanuel, K. A. & Vecchi, G. A. The poleward migration of the location of tropical cyclone maximum intensity. *Nature* **509**, 349–352 (2014).

38. Pesaresi, M. *et al.* Advances on the Global Human Settlement Layer by joint assessment of Earth Observation and population survey data. *International Journal of Digital Earth* **17**, 2390454 (2024).

39. Láng-Ritter, J., Keskinen, M. & Tenkanen, H. Global gridded population datasets systematically underrepresent rural population. *Nat Commun* **16**, 2170 (2025).

40. Copernicus Climate Change Service. ERA5 monthly averaged data on single levels from 1940 to present. Copernicus Climate Change Service (C3S) Climate Data Store (CDS) https://doi.org/10.24381/CDS.F17050D7 (2019).

# Methods

## *Tropical cyclone data*

We used the ImpeRIal college Storm model (IRIS), developed by members of the authorship group, to stochastically generate 10,000 realizations of global tropical cyclone data at a resolution of 0.01° for 1980 and 2020, a period of global anthropogenic climate change and rapid population growth. IRIS is a validated stochastic tropical cyclone wind model that generates tropical cyclones from the point of maximum windspeed, or lifetime maximum intensity (LMI), through decay using historical tropical cyclone track and climatological data[19]. We conducted independent realizations for each or the major tropical cyclone basins: Eastern Pacific, North Atlantic, North Indian, South Indian, South Pacific, Western Pacific. We generated 10,000 years of data for each of these basins and years, returning the storm track (latitude and longitude), maximum windspeed, minimum pressure, and size of tropical cyclones at three-hour time intervals.

For a given year and basin, we generated the number and trajectory of storm tracks in each individual realization from basin-specific International Best Track Archive for Climate Stewardship (IBTrACS, v04r00) historical data from 1980 to 2021. For the 1980 and 2020 realizations, the number and trajectory of storm tracks could come from any of the 42 years in the historical record; only the thermodynamic conditions were specific to 1980 or 2020. We excluded time points prior to the LMI of each observed storm track; relevant to this, the IBTrACS data were truncated from the point of maximum windspeed through decay until windspeeds dropped below the tropical storm threshold (< 34 knots). To determine the tracks of each realization, we sampled, perturbed, and extended — according to its translational motion — storm tracks from the modified record. We estimated windspeed intensity at the origin point of the realized track with ERA5 reanalysis product climatological data[40]; specifically, LMI was derived from potential intensity, calculated using sea surface temperature, vertical temperature, and humidity. For the duration of the tropical cyclone, maximum surface windspeed, $Vmax$, decayed from LMI according to separate decay constants for movement over water and land. Finally, we calculated the wind print by adding symmetric wind speed of the Holland radial wind speed model to a scaled symmetric wind speed due to the storm translation vector[41]. The methodological approach for the IRIS model parameter fitting, simulation process, and validation is fully detailed in previous work[19,42,43].

### *Population data*

We obtained gridded population data from the Global Human Settlement Layer (GHSL R2023A) for 1980 and 2020[44]. We disaggregated the IRIS data from 0.10° resolution to 0.01° to match the population data and joined both with geographic boundary data to enable aggregation by city and subnational district, and among cities globally and by basin.

### *Geographic boundary data*

We used the Global Human Settlement Urban Centre Database (GHS-UCDB R2024A v.1.1) dataset to identify urban centers in 1980 and 2020[46]. The GHS-UCDB defines urban centers (hereafter ‘cities’) by population (minimum 50,000) and density (contiguous grid cells of 1,500 people/$km^2$) consistent with the United Nations Statistical Commission degree of urbanization classification[47]. Cities were assigned to one of the six tropical cyclone storm basins according to IBTrACS storm track data.

We obtained subnational administrative boundaries from the geoBoundaries Global Administrative Database[45]. We assessed tropical cyclone exposure at the first level of subnational boundaries (Administrative Region Level 1; ADM1, hereafter ‘district’), equivalent to states in the United States or provinces in Mainland China. We assessed exposure at each city or district that experienced at least one tropical cyclone during the 1980 or 2020 realizations.

## *Exposure assessment*

We defined tropical cyclone exposure by maximum sustained windspeed and categorized as Cat1+ (≥ 64 knots), Cat3+ (≥ 96 knots), or Cat5+ (≥ 137 knots), consistent with the Saffir-Simpson scale used in the Western Hemisphere[48]. After calculating the change in average annual exposure risk for each exposed city from 1980 to 2020, we restricted the analysis to cities that had an average annual exposure risk increase or decrease of at least 100 people. Storm tracks were generated from a stochastic process that, over 10,000 realizations, could yield one-off, improbable exposure at a given location (here, a specific city). We applied this restriction as a conservative measure to ensure that that unlikely exposure resulting from the storm track generating process did not lead to overstated estimates in average annual exposure risk.

## *Statistical methods*

For each realization (n = 10,000) of each year (1980 or 2020), we calculated annual exposure (AE) to tropical cyclones for every 0.01° grid cell as:

$$\left(AE_{ijl}\right)_k = \left(count_{ijl}\right)_k X \ (population_j)_k \tag{1}$$

where $(count_{ijl})_k$ is the count of tropical cyclones of category $i$ (Cat1+ or Cat5+) in grid cell $j$ (1 to 923,831,568) and year $k$ (1980 or 2020) in simulation $l$ (1 to 10,000); $(population_j)_k$ is the GHSL population for grid cell $j$ and year $k$.

We joined the gridded AE values with city or district boundaries to determine the total annual exposure for the given area, $m$, in simulation $l$. We calculated the change in average annual risk of exposure from 1980 to 2020 as:

$$\Delta AE_{ilm} = (AE_{ilm})_{2020} - (AE_{ilm})_{1980} \tag{2}$$

### *Climate- and population-attributable changes in exposure*

IRIS produced storm tracks that were entirely dependent on the thermodynamic state as defined by potential intensity; year-to-year change, therefore, was solely due to changes in meteorological input data (sea surface temperature, temperature, and humidity). Given this, we found the climate-attributable change in average annual risk of exposure by calculating the change in exposure between 1980 and 2020 while keeping population constant:

Climate-attributable $\Delta AE_{ijl} =$

$$\left(count_{ijl}\right)_{2020} \times \left(poplation_{ij}\right)_{1980} - \left(count_{ijl}\right)_{1980} \times \left(population_{ij}\right)_{1980} \tag{3}$$

reduced to

$$(\left(count_{ijl}\right)_{2020} - \left(count_{ijl}\right)_{1980}) \times \left(population_{ij}\right)_{1980}$$

where $\left(count_{ijl}\right)_{2020}$ and $\left(count_{ijl}\right)_{1980}$ were calculated according to equation 1 for category $i$, grid cell $j$, and simulation $l$. Conversely, we found the population-attributable change in average annual exposure by calculating the change in exposure between 1980 and 2020 while keeping tropical cyclone exposure constant:

Population-attributable $\Delta AE_{ijl} =$

$$\left(count_{ijl}\right)_{2020} \times \left(poplation_{ij}\right)_{2020} - \left(count_{ijl}\right)_{2020} \times \left(population_{ij}\right)_{1980} \tag{4}$$

reduced to

$$((population_{ij})_{2020} - (population_{ij})_{1980}) \times (count_{ijl})_{2020}$$

The climate- (equation 3) and population-attributable (equation 4) changes in average annual risk of exposure sum to the overall (equation 2) change in average annual risk of exposure. As described above, we joined the gridded $\Delta AE_{ijl}$ values with administrative boundaries to determine the total exposure for a given area, $m$, in simulation $l$. This process generated a dataset with 10,000 estimates for annual exposure in 1980 and 2020; the overall, climate-attributable, and population-attributable change between 1980 and 2020; and the percent change between 1980 and 2020 for each geographic unit of analysis (city and district). To calculate the mean and 95% confidence interval (CI) for annual exposure, we bootstrapped (n = 1,000) the dataset by randomly selecting 10,000 values with replacement and calculating the mean of the bootstrapped sample. From the bootstrapped distribution, we found the mean and 95%CI of annual exposure for each exposure estimate and city or district. All references to increases or decreases in average annual exposure risk from 1980 to 2020 refer to changes that were clear of the null.

We evaluated the relative contribution of climate- and population-attributable change using a Bayesian formulation of a linear regression stratified by tropical cyclone category and basin. We regressed the percent population-attributable change on percent climate-attributable change, weighted by 2020 population, separately cities. The terms were modeled with weakly informative Gaussian priors N(0,1000). From the regression results, we calculated a basin- and tropical cyclone category-specific exposure ratios, defined as the ratio of Cat1+ to Cat 3+ or Cat1+ to Cat5+ population-attributable percent increase. We used the R-INLA (version 23.9.9) package to conduct the statistical analyses in R (version 3.6.3).

## Methods References

41. Holland, G. J., Belanger, J. I. & Fritz, A. A Revised Model for Radial Profiles of Hurricane Winds. *Monthly Weather Review* **138**, 4393–4401 (2010).
42. Toumi, R. & Sparks, N. The Hurricane Damage Index (HurDI). *JCRR* **03**, 03–05 (2025).
43. Sparks, N. & Toumi, R. The impact of global warming on U.S. hurricane landfall: a storyline approach. *Environ. Res. Lett.* **20**, 114006 (2025).
44. Schiavina, M., Freire, S. & MacManus, K. GHS-POP R2023A - GHS population grid multitemporal (1975-2030). European Commission, Joint Research Centre (JRC) https://doi.org/10.2905/2FF68A52-5B5B-4A22-8F40-C41DA8332CFE (2023).
45. Runfola, D. *et al.* geoBoundaries: A global database of political administrative boundaries. *PloS one* **15**, e0231866 (2020).
46. European Commission. Joint Research Centre. *Stats in the City :The GHSL Urban Centre Database 2025 : Public Release GHS UCDB R2024.* (Publications Office, LU, 2024).
47. Marí Rivero I. *et al.* GHS Urban Centre Database 2024, multitemporal and multidimensional attributes, R2024A.
48. Taylor, H. T., Ward, B., Willis, M. & Zaleski, W. The saffir-simpson hurricane wind scale. *Atmospheric Administration: Washington, DC, USA* (2010).

**Table 1.** Number of cities with exposure risk, change between 1980 and 2020, and 2020 population globally and by basin for Cat1+ and Cat3+ tropical cyclones.

| **Basin** | **Cat1+ tropical cyclone exposure risk** | | | | **Cat 3+ tropical cyclone exposure risk** | | | |
|---|---|---|---|---|---|---|---|---|
| | No. with exposure risk | Δ 2020 and 1980 | % change | 2020 total population | No. with exposure risk | Δ 2020 and 1980 | % change | 2020 total population |
| All basins | 2,570 | 39,642,840 (95%CI:38,687,310, 40,650,370) | 119.4 (95%CI:116.3%, 122.8%) | 1,496,680,323 | 1,354 | 6,436,560 (95%CI:6,170,820, 6,737,760) | 162.3 (95%CI:154.1%, 170.3%) | 1,048,800,580 |
| North Indian | 963 | 4,013,220 (95%CI:3,692,060, 4,305,070) | 102.4 (95%CI:94%, 111%) | 463,025,750 | 484 | 793,770 (95%CI:708,510, 883,570) | 128.7 (95%CI:113.6%, 145.4%) | 336,806,360 |
| Western Pacific | 953 | 31,818,590 (95%CI:30,843,590, 32,709,660) | 125.1 (95%CI:120.8%, 129.1%) | 631,150,420 | 543 | 5,053,330 (95%CI:4,789,200, 5,299,950) | 175.3 (95%CI:165%, 185.2%) | 498,224,680 |
| North Atlantic | 263 | 1,621,950 (95%CI:1,515,560, 1,724,510) | 91.1 (95%CI:84.8%, 97.4%) | 153,376,660 | 148 | 275,170 (95%CI:247,450, 307,400) | 105.9 (95%CI:93.9%, 118.4%) | 98,430,870 |
| Eastern Pacific | 188 | 1,065,210 (95%CI:989,640, 1,146,140) | 128.1 (95%CI:116.8%, 139.9%) | 74,344,050 | 102 | 195,440 (95%CI:179,680, 211,850) | 171.2 (95%CI:155.2%, 190.1%) | 56,600,730 |
| South Indian | 180 | 319,990 (95%CI:237,400, 410,800) | 74.3 (95%CI:53.7%, 96.1%) | 166,641,550 | 68 | 53,930 (95%CI:39,210, 69,070) | 99.8 (95%CI:72.2%, 134%) | 54,626,500 |
| South Pacific | 23 | 49,690 (95%CI:45,040, 54,940) | 101.4 (95%CI:91.2%, 112.9%) | 8,141,890 | 9 | 7,910 (95%CI:6,600, 9,350) | 86.6 (95%CI:71.8%, 102.9%) | 4,111,440 |

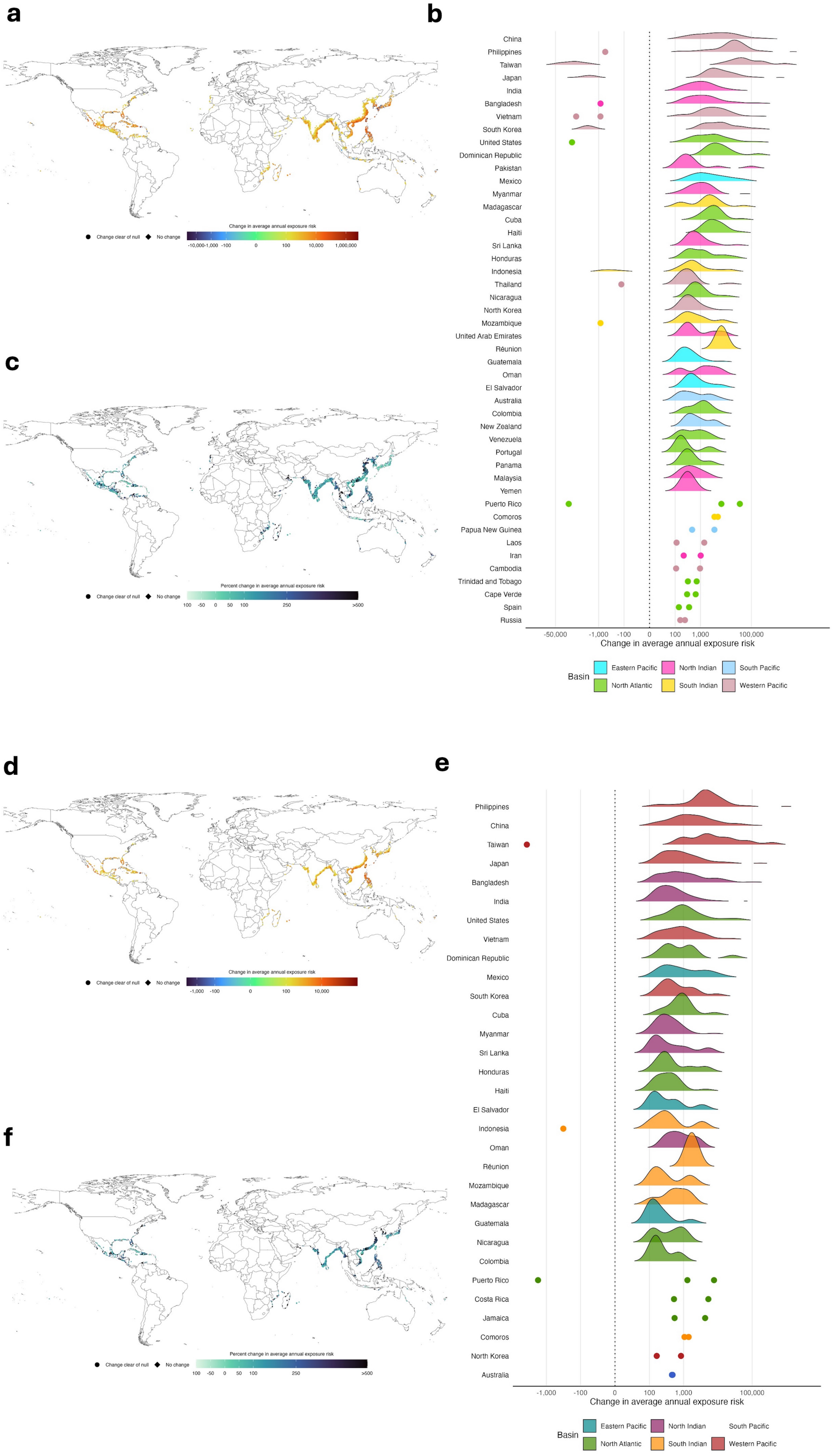

a
Change in average annual exposure risk
Change clear of null
No change
-10,000
-1,000
-100
0
100
10,000
1,000,000
b
China
Philippines
Taiwan
Japan
India
Bangladesh
Vietnam
South Korea
United States
Dominican Republic
Pakistan
Mexico
Myanmar
Madagascar
Cuba
Haiti
Sri Lanka
Honduras
Indonesia
Thailand
Nicaragua
North Korea
Mozambique
United Arab Emirates
Réunion
Guatemala
Oman
El Salvador
Australia
Colombia
New Zealand
Venezuela
Portugal
Panama
Malaysia
Yemen
Puerto Rico
Comoros
Papua New Guinea
Laos
Iran
Cambodia
Trinidad and Tobago
Cape Verde
Spain
Russia
-50,000
-1,000
-100
0
100
1,000
100,000
Change in average annual exposure risk
Basin
Eastern Pacific
North Atlantic
North Indian
South Indian
South Pacific
Western Pacific
c
Percent change in average annual exposure risk
Change clear of null
No change
100
-50
0
50
100
250
>500
d
Change in average annual exposure risk
Change clear of null
No change
-1,000
-100
0
100
10,000
e
Philippines
China
Taiwan
Japan
Bangladesh
India
United States
Vietnam
Dominican Republic
Mexico
South Korea
Cuba
Myanmar
Sri Lanka
Honduras
Haiti
El Salvador
Indonesia
Oman
Réunion
Mozambique
Madagascar
Guatemala
Nicaragua
Colombia
Puerto Rico
Costa Rica
Jamaica
Comoros
North Korea
Australia
-1,000
-100
0
100
1,000
100,000
Change in average annual exposure risk
Basin
Eastern Pacific
North Atlantic
North Indian
South Indian
South Pacific
Western Pacific
f
Percent change in average annual exposure risk
Change clear of null
No change
100
-50
0
50
100
250
>500

**Fig. 1. Change in average annual risk of exposure to tropical cyclones from 1980 to 2020 by city**. The absolute change in average annual number of people exposed to Cat1+ (**a**) tropical cyclones from 1980 to 2020 for each city with any exposure; shape reflects changes clear (circle) or not clear (diamond) of the null. Distribution of change in Cat1+ average annual risk of exposure (**b**) for exposed cities by country or territory. The percent increase in exposure risk to Cat1+ (**c**) from 1980 to 2020 for each city; shape reflects changes clear (circle) or not clear (diamond) of the null. The figures are repeated for absolute change in average annual risk of exposure (**d**), distribution of change in average annual risk of exposure by country or territory (**f**), and percent increase in exposure risk (**e**), for exposure to Cat3+ tropical cyclones. Colors indicate tropical cyclone basins: Eastern Pacific (turquoise), North Atlantic (green), North Indian (pink), South Indian (yellow), South Pacific (blue), and Western Pacific (red); hues reflect tropical cyclone category (light hue = Cat1+; dark hue = Cat3+).

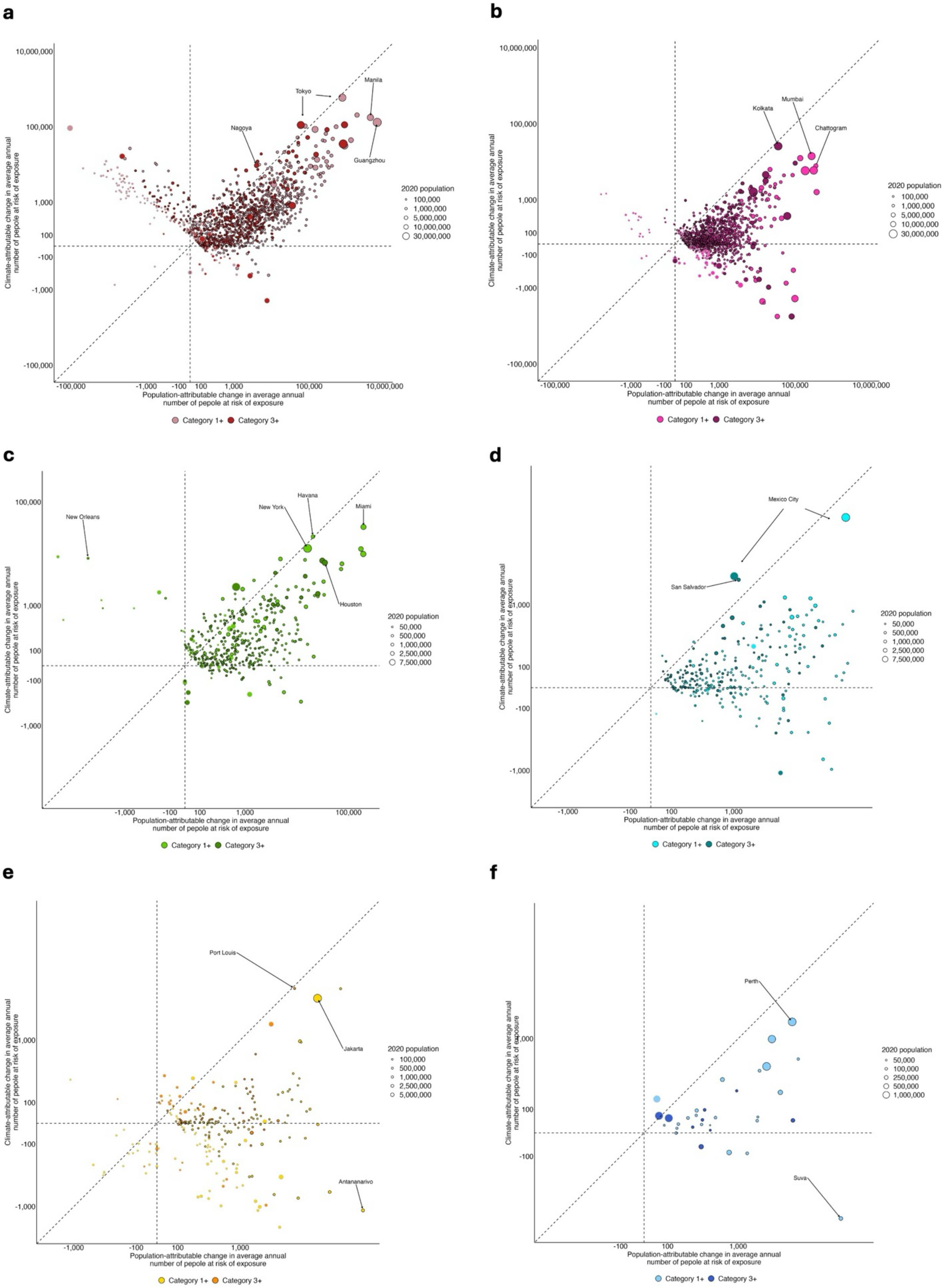

a
10,000,000
100,000
1,000
100
-100
-1,000
-100,000
Climate-attributable change in average annual number of pepole at risk of exposure
Tokyo
Manila
Nagoya
Guangzhou
-100,000
-1,000
-100
100
1,000
100,000
10,000,000
Population-attributable change in average annual number of pepole at risk of exposure
2020 population
100,000
1,000,000
5,000,000
10,000,000
30,000,000
Category 1+
Category 3+
b
10,000,000
100,000
1,000
100
-100
-1,000
-100,000
Climate-attributable change in average annual number of pepole at risk of exposure
Kolkata
Mumbai
Chattogram
-100,000
-1,000
-100
100
1,000
100,000
10,000,000
Population-attributable change in average annual number of pepole at risk of exposure
2020 population
100,000
1,000,000
5,000,000
10,000,000
30,000,000
Category 1+
Category 3+
c
100,000
1,000
100
-100
-1,000
Climate-attributable change in average annual number of pepole at risk of exposure
New Orleans
New York
Havana
Miami
Houston
-1,000
-100
100
1,000
100,000
Population-attributable change in average annual number of pepole at risk of exposure
2020 population
50,000
500,000
1,000,000
2,500,000
7,500,000
Category 1+
Category 3+
d
1,000
100
-100
-1,000
Climate-attributable change in average annual number of pepole at risk of exposure
Mexico City
San Salvador
-1,000
-100
100
1,000
Population-attributable change in average annual number of pepole at risk of exposure
2020 population
50,000
500,000
1,000,000
2,500,000
7,500,000
Category 1+
Category 3+
e
1,000
100
-100
-1,000
Climate-attributable change in average annual number of pepole at risk of exposure
Port Louis
Jakarta
Antananarivo
-1,000
-100
100
1,000
Population-attributable change in average annual number of pepole at risk of exposure
2020 population
100,000
500,000
1,000,000
2,500,000
5,000,000
Category 1+
Category 3+
f
1,000
100
-100
Climate-attributable change in average annual number of pepole at risk of exposure
Perth
Suva
-100
100
1,000
Population-attributable change in average annual number of pepole at risk of exposure
2020 population
50,000
100,000
250,000
500,000
1,000,000
Category 1+
Category 3+

**Figure 2. Comparison of city-level change in average annual risk of exposure from 1980 to 2020 attributable to population and climate.** Change in population- (y-axis) and climate-attributable (x-axis) absolute average annual risk of exposure from 1980 to 2020 in cities for Cat1+ (light hue) and Cat3+ (dark hue) tropical cyclones by basin (**a-f**). Each point represents a city, sized to reflect 2020 population; points without a border are those where the city-level overall absolute change in average annual risk of exposure did not clear the null. Colors indicate tropical cyclone basins: Eastern Pacific (turquoise), North Atlantic (green), North Indian (pink), South Indian (yellow), South Pacific (blue), and Western Pacific (red); hues reflect tropical cyclone category (light hue = Cat1+; dark hue = Cat3+).

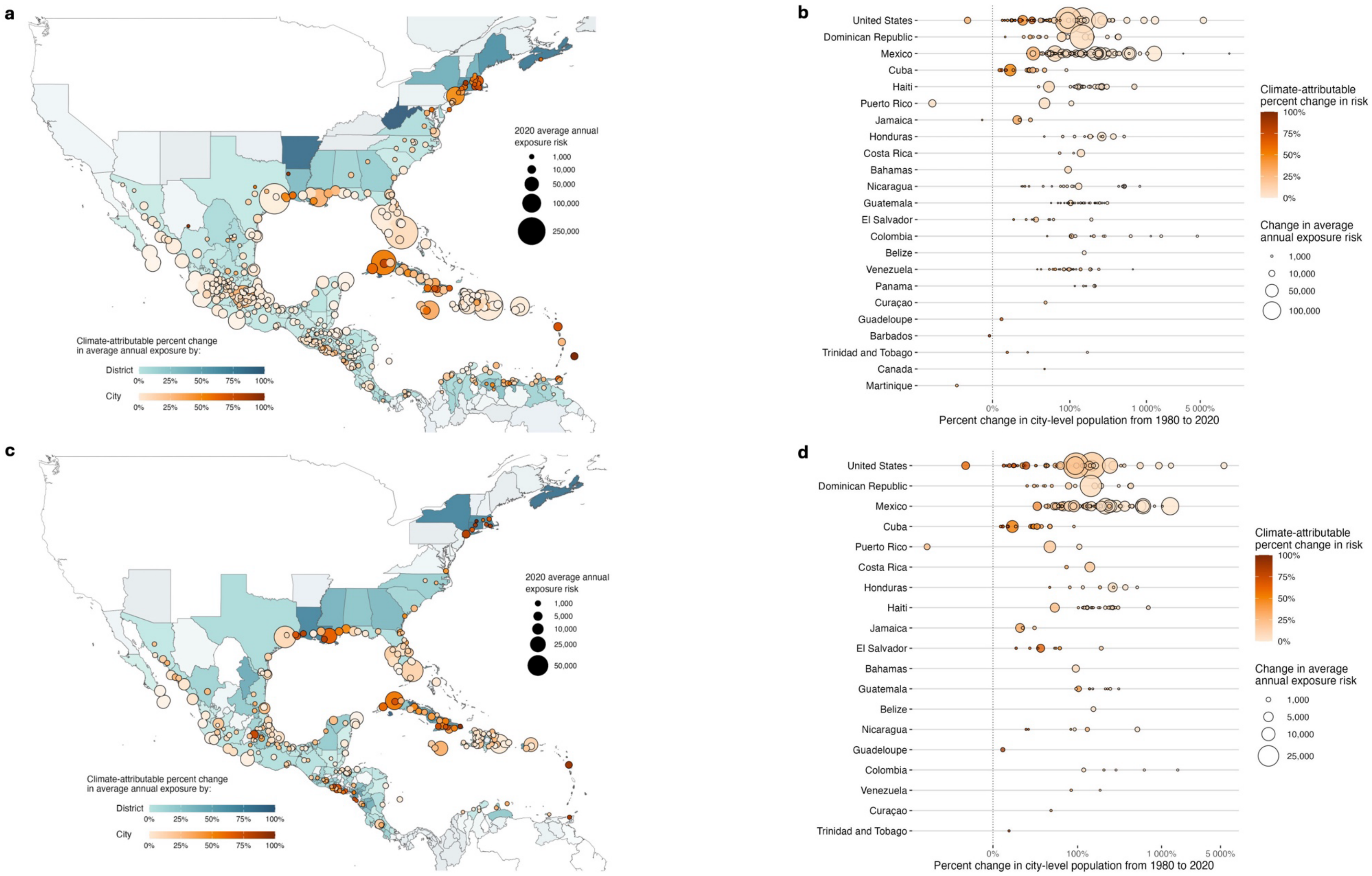

a
2020 average annual exposure risk
1,000
10,000
50,000
100,000
250,000
Climate-attributable percent change in average annual exposure by:
District
0% 25% 50% 75% 100%
City
0% 25% 50% 75% 100%
b
United States
Dominican Republic
Mexico
Cuba
Haiti
Puerto Rico
Jamaica
Honduras
Costa Rica
Bahamas
Nicaragua
Guatemala
El Salvador
Colombia
Belize
Venezuela
Panama
Curaçao
Guadeloupe
Barbados
Trinidad and Tobago
Canada
Martinique
0% 100% 1 000% 5 000%
Percent change in city-level population from 1980 to 2020
Climate-attributable percent change in risk
100%
75%
50%
25%
0%
Change in average annual exposure risk
1,000
10,000
50,000
100,000
c
2020 average annual exposure risk
1,000
5,000
10,000
25,000
50,000
Climate-attributable percent change in average annual exposure by:
District
0% 25% 50% 75% 100%
City
0% 25% 50% 75% 100%
d
United States
Dominican Republic
Mexico
Cuba
Puerto Rico
Costa Rica
Honduras
Haiti
Jamaica
El Salvador
Bahamas
Guatemala
Belize
Nicaragua
Guadeloupe
Colombia
Venezuela
Curaçao
Trinidad and Tobago
0% 100% 1 000% 5 000%
Percent change in city-level population from 1980 to 2020
Climate-attributable percent change in risk
100%
75%
50%
25%
0%
Change in average annual exposure risk
1,000
5,000
10,000
25,000

**Figure 3. Climate-attributable percent change in average annual risk of exposure to tropical cyclones in North America by city and district.** Climate-attributable percent change in average annual exposure risk to Cat1+ (**a**) from 1980 to 2020 for districts (n = 389; teal shade) and cities (n = 426; orange shade) exposed to tropical cyclones. Districts shaded grey are those where the overall absolute change did not clear the null. Point size reflects 2020 average annual number of people at risk of exposure in cities that had a change clear of the null. The overall change in Cat1+ average annual exposure risk (size) for each city (**b**) by the percent change in city-level population from 1980 to 2020 (y-axis) grouped by country or territory. Point shade reflects the climate-attributable percent change in exposure risk. The figures are repeated for Cat3+ district- and city-level climate-attributable percent change in exposure risk (**c**) and change in average annual exposure by percent change in city population (**d**).

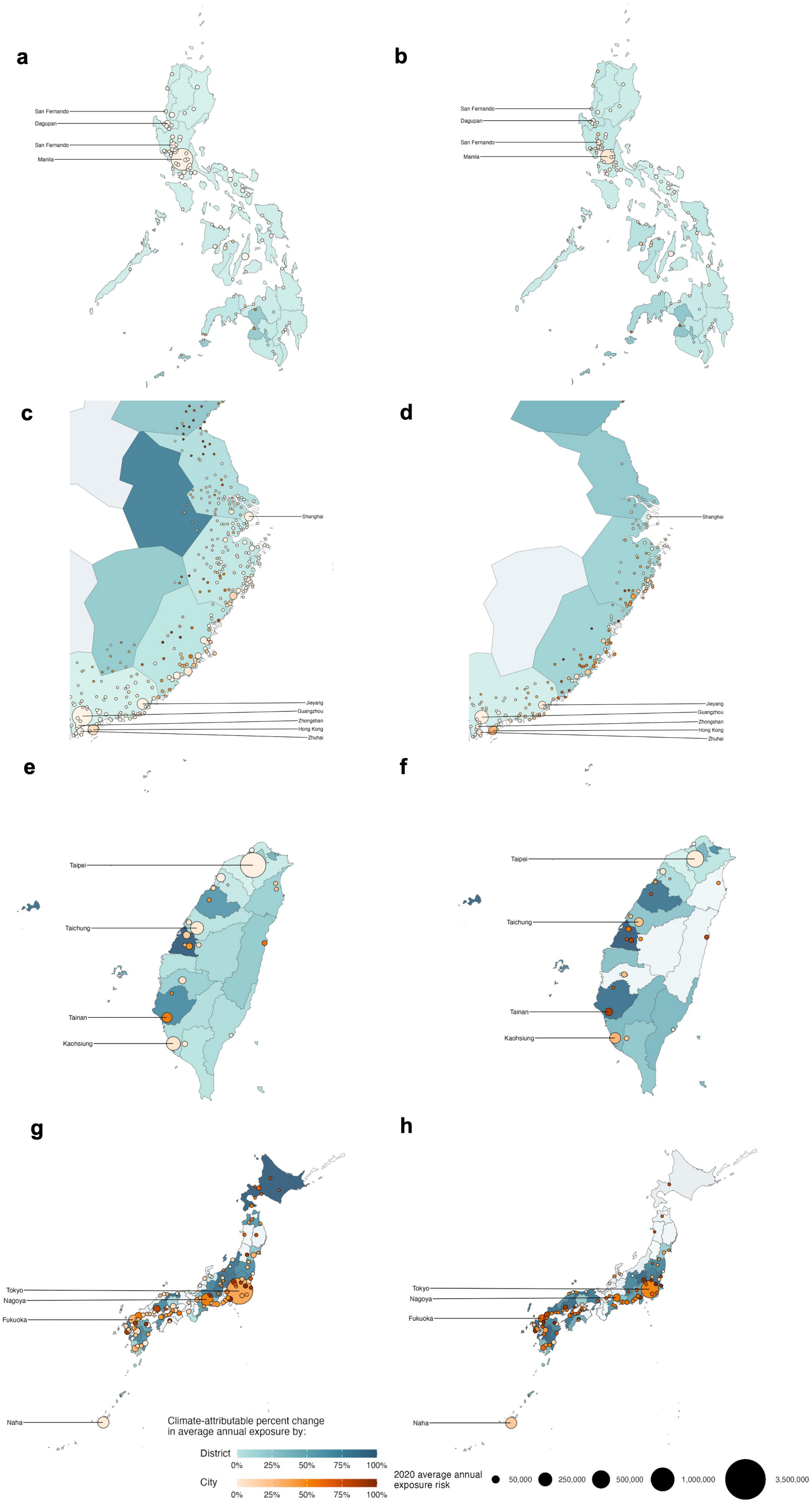

a
San Fernando
Dagupan
San Fernando
Manila
b
San Fernando
Dagupan
San Fernando
Manila
c
Shanghai
Jieyang
Guangzhou
Zhongshan
Hong Kong
Zhuhai
d
Shanghai
Jieyang
Guangzhou
Zhongshan
Hong Kong
Zhuhai
e
Taipei
Taichung
Tainan
Kaohsiung
f
Taipei
Taichung
Tainan
Kaohsiung
g
Tokyo
Nagoya
Fukuoka
Naha
h
Tokyo
Nagoya
Fukuoka
Naha
Climate-attributable percent change in average annual exposure by:
District
0% 25% 50% 75% 100%
City
0% 25% 50% 75% 100%
2020 average annual exposure risk
50,000
250,000
500,000
1,000,000
3,500,000

**Figure 4. Climate-attributable percent change in average annual risk of exposure to tropical cyclones in East Asia by city and district.** Climate-attributable percent change in exposure risk from 1980 to 2020 for districts (teal shade) and cities (orange shade) exposed to Cat1+ and Cat3+ tropical cyclones in the Philippines (**a, b**), Mainland China (**c, d**), Taiwan (**e, f**), and Japan (**g, h**); districts shaded grey are those where the overall absolute change did not clear the null. Point size reflects the 2020 average annual risk of exposure in cities that had a change clear of the null.

# Supplementary Text

*Overall change in exposure risk among cities globally and by country or territory for Cat5+*

Globally, from 1980 to 2020, the average annual exposure risk to Cat5+ tropical cyclones in cities increased by 395.6% (95% CI:3 21.2%, 490.3%) from 50,160 (95% CI: 42,870, 57,920) people in 1980 to 248,130 (95% CI: 221,860, 276,430) people in 2020 (Extended Data Fig.1a, Extended Data Table 9). Cat 5+ exposure risk increased in 210 of 255 (82.4%) exposed cities; no cities had decreased exposure risk (Extended Data Table 2). For Cat5+, 105,830 (95% CI: 81,620, 129,460) of the global 198,050 (95% CI: 171,630, 229,920) person increase in exposure risk occurred in Western Pacific basin cities (e.g., Manila, Philippines; Kaohsiung, Taiwan); the largest relative increase (510.4; 95% CI: 343.7%, 769.2%) also occurred in Western Pacific basin cities (e.g., Guangzhou and Chiayi, Mainland China) (Extended Data Table 1).

For Cat5+ exposed cities aggregated by country or territory, the Philippines had the largest absolute increase in average annual exposure risk (+78,620;95% CI: 56,250, 104,830) (Extended Data Fig. 1b; online material). In the Philippines, 60 of 64 (93.8%) exposed cities had increased exposure risk and seven cities (e.g., Manila, Cebu City, top two by absolute increase in exposure risk) had 2020 exposure risk of more than 1,000 people (online material). Manila had a 2020 exposure risk of 49,200 (95% CI: 30,000, 72,170) people, more than five times more than the next most-exposed city (Mumbai, India). Cities in India (e.g., Mumbai, Chennai), Bangladesh (e.g., Chattogram, Ramu), Mexico (e.g., Cancún, Veracruz), and the United States (e.g., Miami, Tampa) had the second- through fifth most aggregated exposure risk: 28 of 44 (63.6%) cities in India (+28,630; 95% CI: 15,440, 43,250), 15 of 17 (88.2%) cities in Bangladesh (16,920; 95% CI: 11,850, 23,090), 28 of 31 (90.3%) in Mexico (+16,650 (95% CI: 14,400, 19,000), and 16 of 18 (88.9%) in the United States (+14,890 (95% CI: 11,160, 19,050).

For Cat5+, the largest relative average annual exposure risk increases occurred in El Salvador, which had no exposure risk in 1980, the Dominican Republic, and Oman with exposure risks of 370 (95% CI: 10, 910), 1,050 (95% CI: 230, 2,120), 320 (95% CI: 60, 690) people, respectively, in 2020 (Extended Data Fig. 1c, online material). In these cases, exposure risk occurred in a single city within each country (San Salvador, El Salvador; Santo Domingo, Dominican Republic; Seeb, Oman). The other countries or territories with the largest relative aggregated exposure risk were Bangladesh (1,097.8%; 95% CI: 641.5%, 2,030.5%) and Japan, which had no exposure risk in 1980.

### *Comparing climate- and population-attributable change in exposure risk in cities by basin*

By basin for cities, the largest average annual exposure risk increases occurred among Western Pacific cities where increased Cat1+ exposure risk was 3.8 times (95% CrI: 3.8, 3.8) and Cat3+ exposure 4.1 times (95% CrI: 4.1, 4.1) more population-attributable than climate-attributable (Extended Data Table 4). For Cat5+, exposure risk was less population-attributable compared to Cat1+ and Cat3+ (1.9 times more population-attributable; 95% CrI: 1.9, 1.9). North Indian basin cities had the largest difference in attributable exposure risk by tropical cyclone severity as increased exposure risk for Cat1+ was 19.1 times (95% CrI: 19.1, 19.1), for Cat3+ was 1.0 times (95% CrI: 1.0, 1.0), and for Cat5+ was 1.3 times (95% CrI: 1.3, 1.3) more population-attributable than climate-attributable (Fig. 3b). In North Atlantic basin cities, increased exposure risk for Cat1+ was 5.4 times (CrI: 5.4, 5.4), for Cat3+ was 3.8 times (95% CrI: 3.8, 3.8), and for Cat5+ was 1.2 times (1.2; CrI: 1.2, 1.2) more population-attributable (Fig. 3c). In Eastern Pacific basin cities, increased exposure risk for Cat1+ was 1.7 times (CrI: 1.7, 1.7) and Cat5+ was 0.5 times (CrI: 0.5, 0.5) more population-attributable than climate-attributable; conversely, Cat3+ exposure risk was -0.4 times (CrI: -0.4, -0.4) less population-attributable than climate-attributable (Fig. 3d). South Indian basin cities had the smallest difference in attributable exposure risk by tropical cyclone severity as increased exposure risk for Cat1+ was 0.9 times (CrI: 0.9, 0.9) and for Cat3+ was 1.0 times (95% CrI: 1.0, 1.0) more population-attributable than climate-attributable; Cat5+ exposure risk was -0.2 times (95% CrI: -0.2, -0.2) less population-attributable than climate-attributable (Fig. 3e). In South Pacific basin cities, increased exposure risk for Cat1+ was 0.9 times (95% CrI: 0.9, 0.9), for Cat3+ was 2.7 times (95% CrI: 2.6, 2.7), and for Cat5+ was 3.2 times (95% CrI: 3.2, 3.2) more population-attributable than climate-attributable (Fig. 3f).

### *Climate- and population-attributable change in Cat5+ exposure risk in cities*

By basin, in the Western Pacific climate was the primary driver — responsible for $\geq$ 50% of the total increase in average annual exposure risk — for Cat5+ exposure risk in 15 (13.8%; e.g., Kaohsiung and Taipei, Taiwan were top two by exposure risk increases) and a partial driver — responsible for any of the total increase clear of the null — in 62 (56.9%; Manila, Philippines; Kaohsiung) of 109 exposed cities (Fig. 3a). In the North Indian basin climate was the primary driver in nine (13.0%; e.g., Noakhali and Daganbhuiyan, Bangladesh) and a partial driver in 27 (39.1%; e.g., Chattogram and Ramu, Bangladesh) of 69 exposed cities (Fig. 3b); in the North Atlantic basin climate was the primary driver in seven (21.2%; Kingston, Jamaica; New Orleans, USA) and a partial driver in 18 (54.5%; e.g., Miami, USA;

Tampa; USA) of 33 exposed cities (Fig. 3c). In the Eastern Pacific basin climate was the primary driver in five (15.2%; e.g., Tampico, Mexico; San Salvador, El Salvador) and a partial driver in 20 (60.6%; e.g., Cancún and Veracruz, Mexico) of 33 exposed cities (Fig. 3d); in the South Indian basin climate was the primary driver in one (0.10%; Port Louis, Mauritius) of 10 exposed cities (Fig. 3e). There was no Cat5+ exposure risk in the South Pacific basin.

For Cat5+ tropical cyclone exposure, 128 cities experienced climate-attributable increased average annual exposure risk from 1980 to 2020 (Extended Data Table 2, online material). Pingtung City, Taiwan (+470; 95% CI: 200, 770), was the only city with completely climate-attributable increased exposure risk. New Orleans, United States, experienced climate-attributable increased Cat5+ exposure risk despite no change in city-level overall exposure due to decreased population-attributable exposure risk, indicating population loss (Extended Data Table 2; online material). Two cities experienced climate-attributable Cat5+ increased exposure risk in countries or territories that had no climate-attributable change in exposure risk; Jaffna, Sri Lanka and San Juan, Puerto Rico, had climate-attributable increased Cat5+ exposure risk despite no change in country-level exposure risk.

**Extended Data Fig.1a**

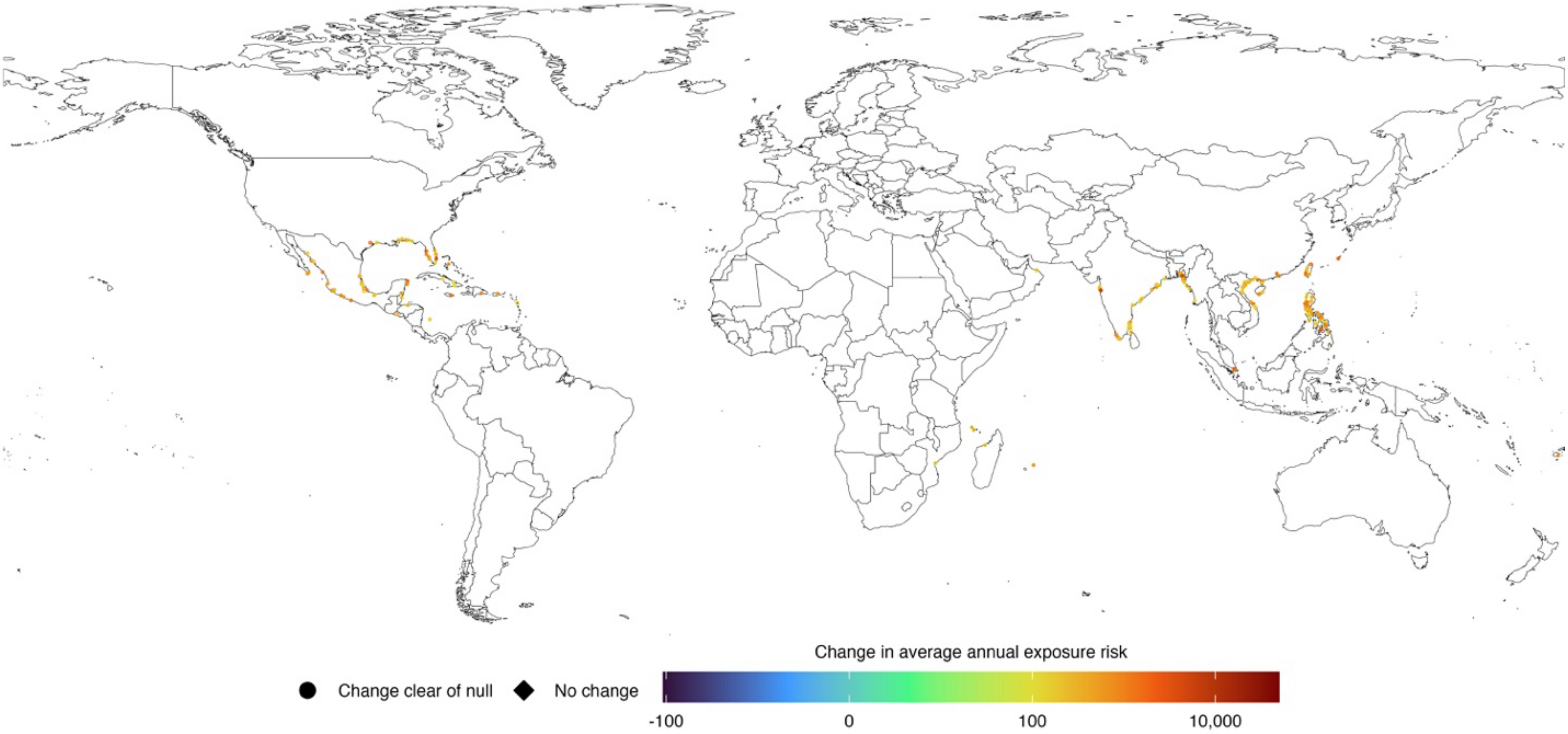

**Extended Data Fig.1b**

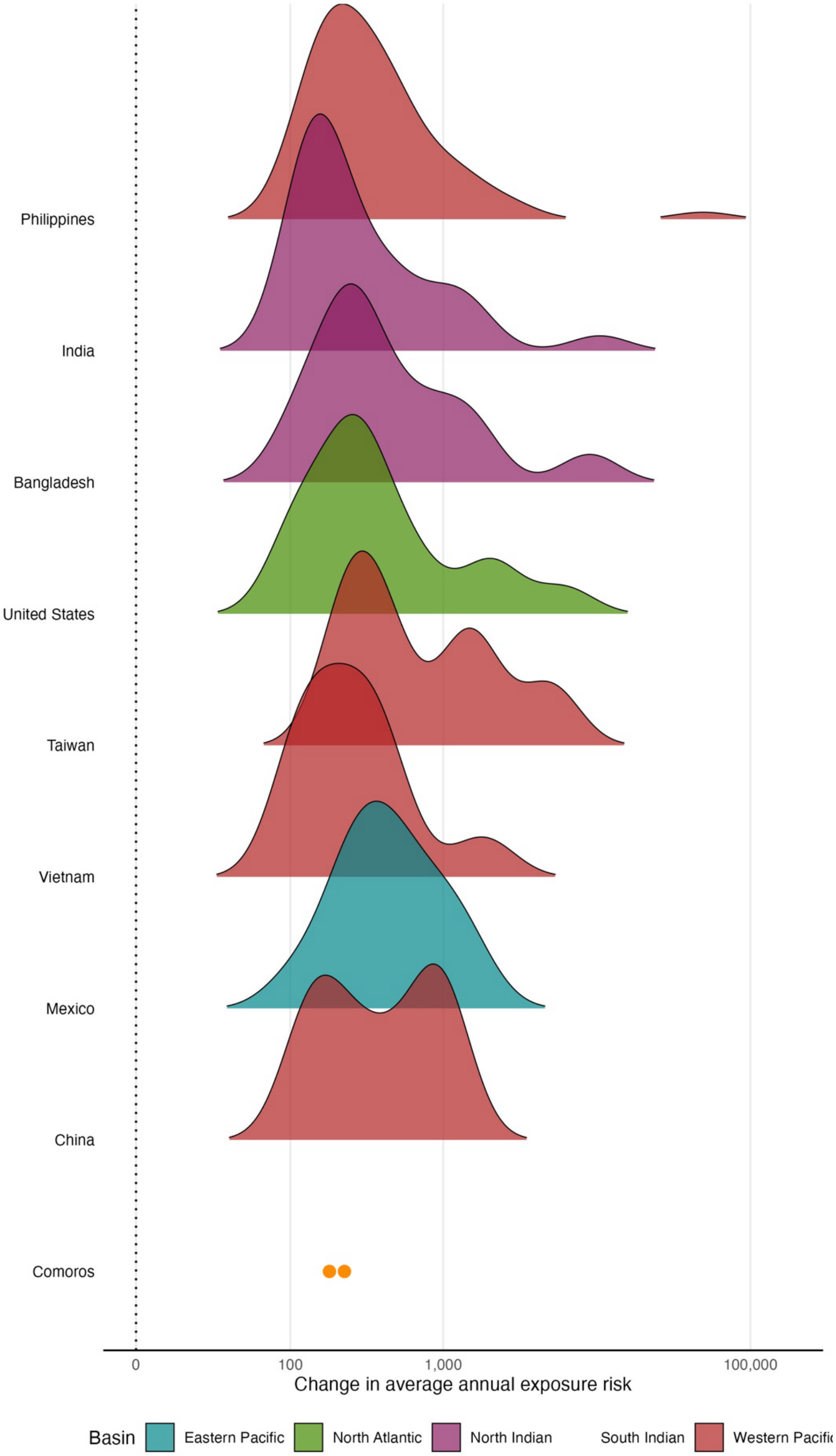

**Extended Data Fig. 1c**

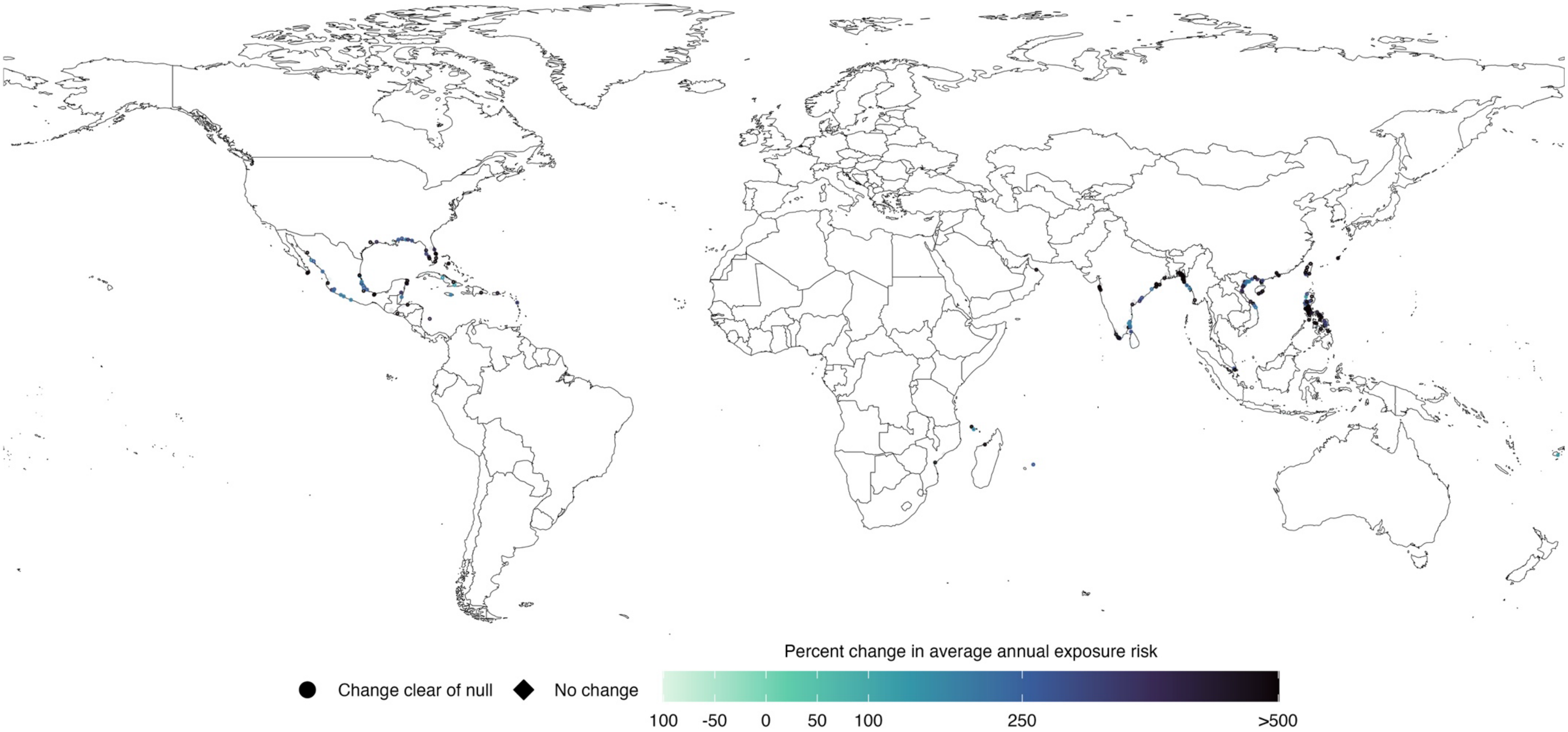

**Extended Data Figure 1**. **Change in average annual risk of exposure to tropical cyclones from 1980 to 2020 by city**. The absolute change in average annual number of people exposed to Cat5+ (**a**) tropical cyclones from 1980 to 2020 for each city with any exposure; shape reflects changes clear (circle) or not clear (diamond) of the null. Distribution of change in Cat5+ average annual risk of exposure (**b**) for exposed cities by country or territory. The percent increase in exposure risk to Cat5+ (**c**) from 1980 to 2020 for each city; shape reflects changes clear (circle) or not clear (diamond) of the null. Colors indicate tropical cyclone basins: Eastern Pacific (turquoise), North Atlantic (green), North Indian (pink), South Indian (yellow), South Pacific (blue), and Western Pacific (red); hues reflect tropical cyclone category (light hue = Cat1+; dark hue = Cat3+).

# Extended Data Fig.2

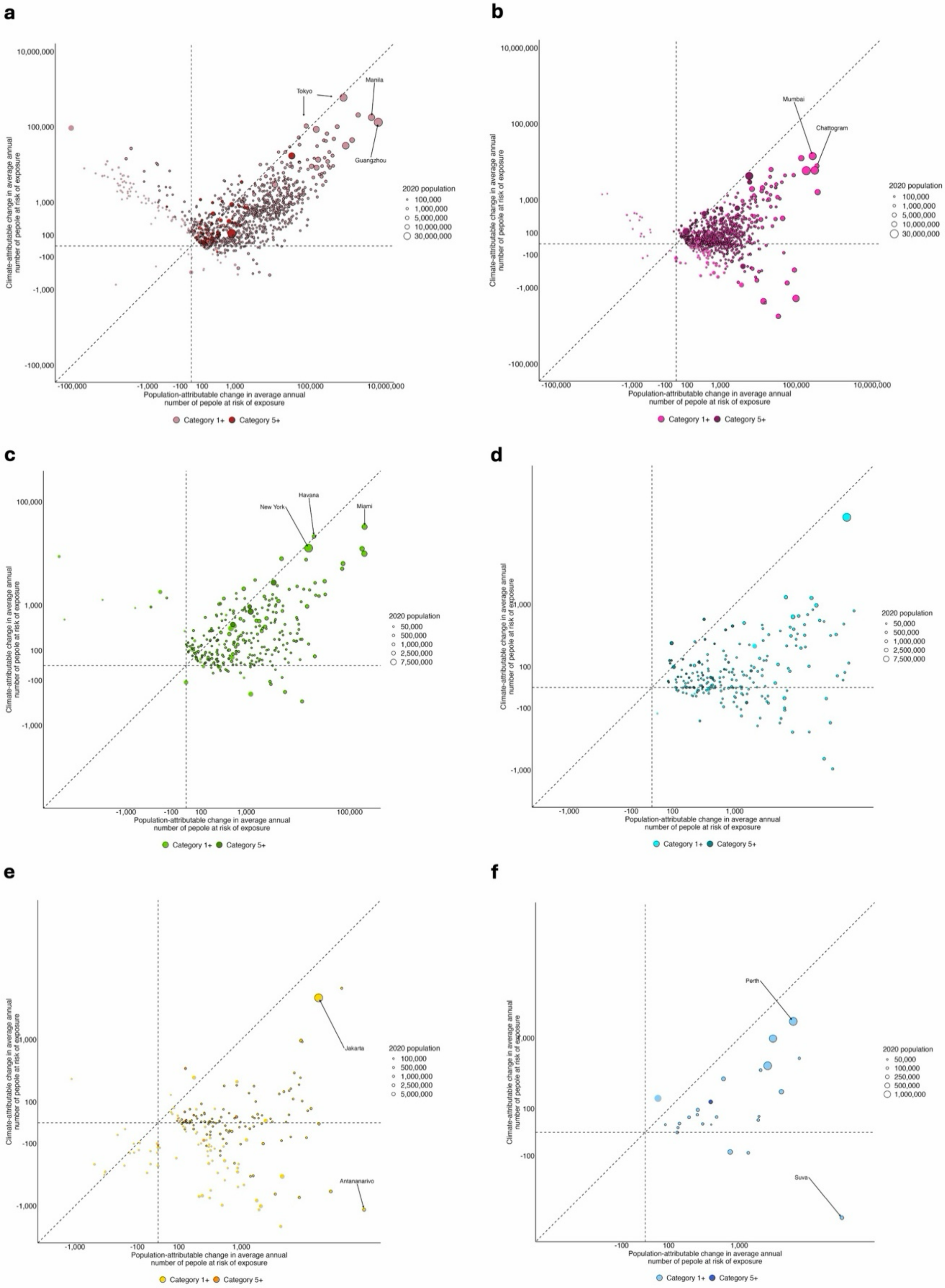

**Extended Data Figure 2. Comparison of city-level change in average annual risk of exposure from 1980 to 2020 attributable to population and climate.** Change in population- (y-axis) and climate-attributable (x-axis) absolute average annual risk of exposure from 1980 to 2020 in cities for Cat1+ (light hue) and Cat5+ (dark hue) tropical cyclones by basin (**a-f**). Each point represents a city, sized to reflect 2020 population; points without a border are those where the city-level overall absolute change in average annual risk of exposure did not clear the null. Colors indicate tropical cyclone basins: Eastern Pacific (turquoise), North Atlantic (green), North Indian (pink), South Indian (yellow), South Pacific (blue), and Western Pacific (red); hues reflect tropical cyclone category (light hue = Cat1+; dark hue = Cat3+).

# Extended Data Fig.3

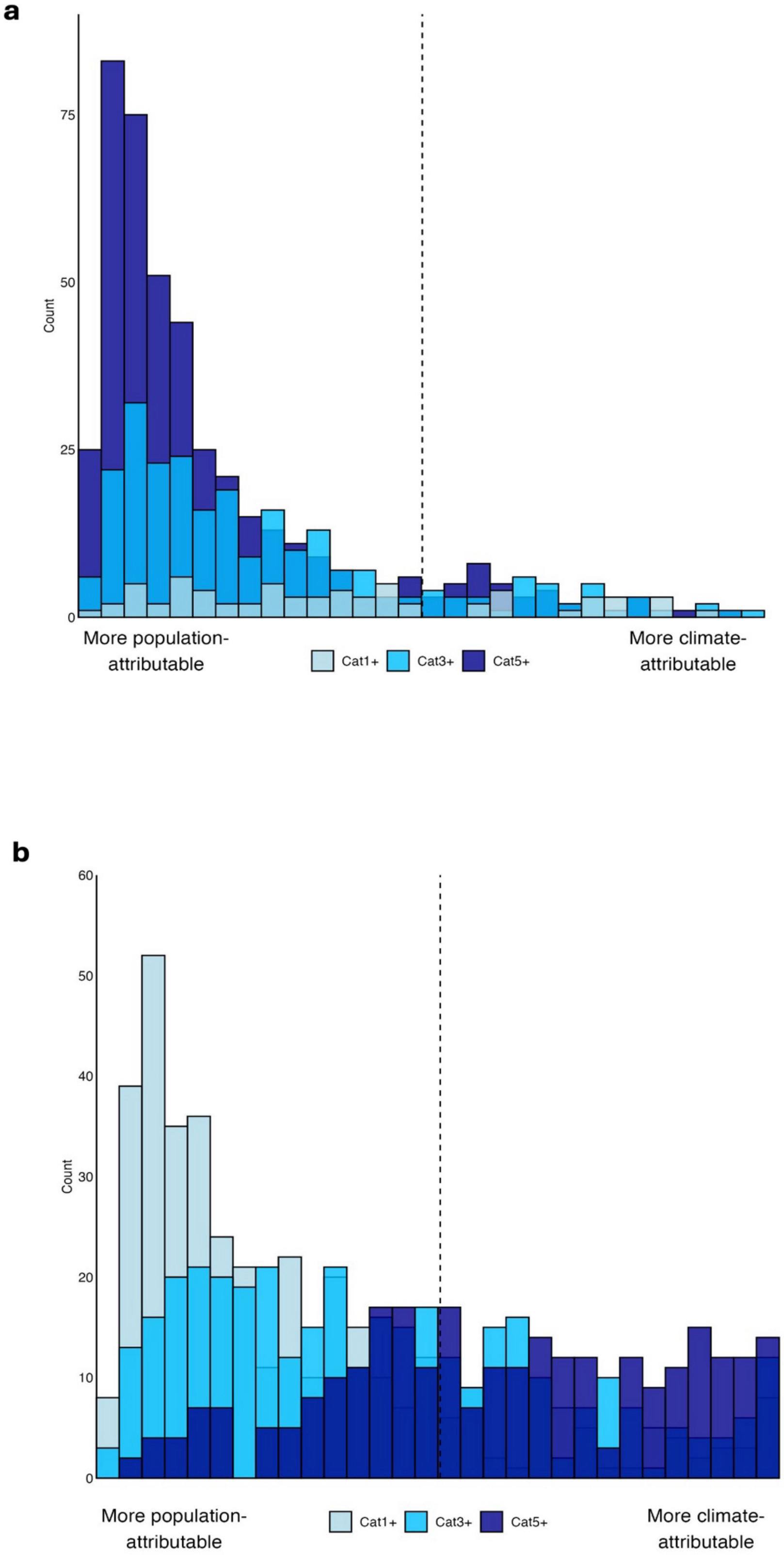

**Extended Data Fig.3. Percent change in average annual exposure risk attributable to climate by city and district in North America**. For each city (**a**) and district (state) (**b**) in North America, the estimated proportion of overall change in Cat1+ (light blue), Cat3+ (medium blue), and Cat5+ (dark blue) average annual exposure risk that was climate-attributable. The x-axis is the percent of the overall change in average annual exposure risk from 1980 to 2020 attributable to climate. .

**Extended Data Table 1.** Average annual exposure risk to Cat1+ and Cat3+ tropical cyclones in cities globally and by basin.

| **Basin** | **Cat1+ tropical cyclone exposure** | | | | **Cat 3+ tropical cyclone exposure** | | | |
|---|---|---|---|---|---|---|---|---|
| | 1980 | 2020 | Δ 2020 and 1980 | % change | 1980 | 2020 | Δ 2020 and 1980 | % change |
| Global | 33,181,070 (95% CI: 32,803,670, 33,592,150) | 72,792,610 (95% CI: 71,936,260, 73,689,460) | 39,642,840 (95% CI: 38,687,310, 40,650,370) | 119.4 (95% CI: 116.3%, 122.8%) | 3,969,850 (95% CI: 3,877,290, 4,070,180) | 10,408,990 (95% CI: 10,157,090, 10,651,330) | 6,436,560 (95% CI: 6,170,820, 6,737,760) | 162.3 (95% CI: 154.1%, 170.3%) |
| Eastern Pacific | 831,130 (95% CI: 794,330, 870,320) | 1,899,540 (95% CI: 1,824,170, 1,973,540) | 1,065,210 (95% CI: 989,640, 1,146,140) | 128.1 (95% CI: 116.8%, 139.9%) | 114,090 (95% CI: 107,940, 120,940) | 309,080 (95% CI: 295,910, 325,600) | 195,440 (95% CI: 179,680, 211,850) | 171.2 (95% CI: 155.2%, 190.1%) |
| North Atlantic | 1,777,450 (95% CI: 1,731,070, 1,827,960) | 3,401,000 (95% CI: 3,310,170, 3,486,800) | 1,621,950 (95% CI: 1,515,560, 1,724,510) | 91.1 (95% CI: 84.8%, 97.4%) | 260,240 (95% CI: 247,360, 271,660) | 536,920 (95% CI: 511,670, 562,040) | 275,170 (95% CI: 247,450, 307,400) | 105.9 (95% CI: 93.9%, 118.4%) |
| North Indian | 3,920,900 (95% CI: 3,787,460, 4,057,400) | 7,932,910 (95% CI: 7,656,860, 8,207,850) | 4,013,220 (95% CI: 3,692,060, 4,305,070) | 102.4 (95% CI: 94%, 111%) | 615,290 (95% CI: 580,000, 652,950) | 1,409,190 (95% CI: 1,335,980, 1,494,190) | 793,770 (95% CI: 708,510, 883,570) | 128.7 (95% CI: 113.6%, 145.4%) |
| South Indian | 435,190 (95% CI: 386,840, 487,640) | 756,120 (95% CI: 688,910, 826,010) | 319,990 (95% CI: 237,400, 410,800) | 74.3 (95% CI: 53.7%, 96.1%) | 53,500 (95% CI: 47,160, 61,280) | 106,780 (95% CI: 95,490, 119,900) | 53,930 (95% CI: 39,210, 69,070) | 99.8 (95% CI: 72.2%, 134%) |
| South Pacific | 48,920 (95% CI: 46,900, 51,010) | 98,730 (95% CI: 94,370, 103,040) | 49,690 (95% CI: 45,040, 54,940) | 101.4 (95% CI: 91.2%, 112.9%) | 9,130 (95% CI: 8,510, 9,780) | 17,050 (95% CI: 15,930, 18,290) | 7,910 (95% CI: 6,600, 9,350) | 86.6 (95% CI: 71.8%, 102.9%) |
| Western Pacific | 25,434,440 (95% CI: 25,060,110, 25,795,250) | 57,253,750 (95% CI: 56,334,950, 58,081,800) | 31,818,590 (95% CI: 30,843,590, 32,709,660) | 125.1 (95% CI: 120.8%, 129.1%) | 2,886,160 (95% CI: 2,804,660, 2,971,210) | 7,943,380 (95% CI: 7,700,630, 8,187,210) | 5,053,330 (95% CI: 4,789,200, 5,299,950) | 175.3 (95% CI: 165%, 185.2%) |

**Extended Data Table 2**. Number of cities categorized by drivers of average annual exposure risk to Cat1+ and Cat3+ tropical cyclones.

| | City change in average annual risk of exposure | Climate-attributable increase + population-attributable increase | No climate- or population-attributable change clear of the null | Climate-attributable increase | Climate-attributable decrease | Climate-attributable increase + population-attributable decrease | Population-attributable increase | Population-attributable decrease | Population-attributable increase + climate-attributable decrease | Total |
| --- | --- | --- | --- | --- | --- | --- | --- | --- | --- | --- |
| Cat1+ | Increase | 534 | 0 | 1 | 0 | 24 | 1,651 | 1 | 2 | 2,213 |
| | Decrease | 0 | 0 | 0 | 2 | 21 | 0 | 20 | 0 | 43 |
| | Null | 0 | 34 | 0 | 0 | 36 | | 42 | 4 | 314 |
| Cat 3+ | Increase | 377 | 0 | 2 | 0 | 32 | 762 | 0 | 0 | 1,173 |
| | Decrease | 0 | 0 | 0 | 0 | 1 | 0 | 2 | 0 | 3 |
| | Null | 0 | 28 | 0 | 0 | 18 | 120 | 9 | 3 | 178 |
| Cat 5+ | Increase | 126 | 0 | 0 | 0 | 1 | 83 | 0 | 0 | 210 |
| | Null | 0 | 17 | 0 | 0 | 1 | 26 | 1 | 0 | 45 |

**Extended Data Table 3**. Average annual exposure risk to Cat1+ and Cat3+ tropical cyclones in cities by country or territory in 1980 and 2020.

| Country or territory | Cat1+ tropical cyclone exposure risk | | | | Cat 3+ tropical cyclone exposure risk | | | | Basin |
|---|---|---|---|---|---|---|---|---|---|
| | 1980 | 2020 | Δ 2020 and 1980 | % change | 1980 | 2020 | Δ 2020 and 1980 | % change | |
| Algeria | 130 (95% CI: 0, 320) | 250 (95% CI: 0, 620) | 110 (95% CI: -210, 550) | 77.9 (95% CI: -445.7%, 4,667.4%) | — | — | — | — | North Atlantic |
| Australia | 10,330 (95% CI: 8,980, 11,780) | 26,110 (95% CI: 22,860, 29,300) | 15,790 (95% CI: 12,290, 19,250) | 153.2 (95% CI: 113.5%, 195.4%) | 890 (95% CI: 760, 1,040) | 2,150 (95% CI: 1,720, 2,630) | 1,230 (95% CI: 790, 1,760) | 138.1 (95% CI: 87.3%, 203.6%) | South Pacific |
| Bahamas | 11,060 (95% CI: 10,320, 11,870) | 23,930 (95% CI: 22,310, 25,520) | 12,810 (95% CI: 11,140, 14,570) | 115.7 (95% CI: 98.4%, 134.2%) | 2,430 (95% CI: 2,090, 2,770) | 5,170 (95% CI: 4,460, 5,930) | 2,720 (95% CI: 1,950, 3,520) | 112.7 (95% CI: 77.2%, 150.7%) | North Atlantic |
| Bangladesh | 981,790 (95% CI: 920,500, 1,045,230) | 2,137,270 (95% CI: 2,005,250, 2,283,920) | 1,154,510 (95% CI: 998,200, 1,316,290) | 117.8 (95% CI: 101%, 135.3%) | 154,950 (95% CI: 137,840, 172,070) | 401,540 (95% CI: 362,400, 441,950) | 246,960 (95% CI: 201,920, 293,070) | 160.4 (95% CI: 126.9%, 193.4%) | North Indian |
| Barbados | 6,770 (95% CI: 6,110, 7,390) | 8,020 (95% CI: 7,340, 8,760) | 1,290 (95% CI: 370, 2,270) | 18.9 (95% CI: 5.3%, 34.2%) | 790 (95% CI: 570, 1,030) | 1,080 (95% CI: 820, 1,350) | 290 (95% CI: -30, 630) | 35.7 (95% CI: -3.8%, 88.7%) | North Atlantic |
| Belize | 2,430 (95% CI: 2,250, 2,590) | 6,100 (95% CI: 5,710, 6,520) | 3,660 (95% CI: 3,240, 4,100) | 151 (95% CI: 131%, 173.4%) | 650 (95% CI: 580, 740) | 1,770 (95% CI: 1,540, 1,980) | 1,120 (95% CI: 860, 1,380) | 170.8 (95% CI: 128.4%, 217.3%) | North Atlantic |
| Cambodia | 510 (95% CI: 300, 760) | 1,620 (95% CI: 670, 2,870) | 1,050 (95% CI: 170, 2,300) | 207.7 (95% CI: 30.9%, 552.3%) | — | — | — | — | Western Pacific |
| Canada | 90 (95% CI: 20, 160) | 320 (95% CI: 160, 530) | 250 (95% CI: 70, 440) | 291.1 (95% CI: 66.2%, 1,263.4%) | — | — | — | — | North Atlantic |
| Cabo Verde | 320 (95% CI: 250, 390) | 1,270 (95% CI: 1,040, 1,500) | 960 (95% CI: 720, 1,200) | 301.1 (95% CI: 211.9%, 416.8%) | — | — | — | — | North Atlantic |

| **Country or territory** | **Cat1+ tropical cyclone exposure risk** | | | | **Cat 3+ tropical cyclone exposure risk** | | | | **Basin** |
|---|---|---|---|---|---|---|---|---|---|
| | 1980 | 2020 | Δ 2020 and 1980 | % change | 1980 | 2020 | Δ 2020 and 1980 | % change | |
| China | 8,023,850 (95% CI: 7,849,320, 8,193,360) | 26,060,800 (95% CI: 25,472,920, 26,654,520) | 18,025,530 (95% CI: 17,353,720, 18,622,640) | 224.7 (95% CI: 215.2%, 234.5%) | 776,320 (95% CI: 735,720, 818,270) | 3,075,580 (95% CI: 2,923,070, 3,232,170) | 2,299,690 (95% CI: 2,138,190, 2,474,090) | 296.1 (95% CI: 272%, 324.9%) | Western Pacific |
| Colombia | 7,150 (95% CI: 5,520, 8,880) | 24,670 (95% CI: 20,180, 29,780) | 17,470 (95% CI: 12,300, 22,220) | 244.2 (95% CI: 165%, 350.7%) | 690 (95% CI: 510, 1,010) | 1,940 (95% CI: 1,560, 2,430) | 1,260 (95% CI: 730, 1,770) | 182.3 (95% CI: 94.4%, 298.2%) | North Atlantic |
| Comoros | 5,890 (95% CI: 5,360, 6,430) | 14,220 (95% CI: 12,910, 15,610) | 8,390 (95% CI: 6,920, 9,890) | 142.3 (95% CI: 115.7%, 172.5%) | 1,420 (95% CI: 1,170, 1,690) | 3,910 (95% CI: 3,250, 4,570) | 2,450 (95% CI: 1,710, 3,200) | 173 (95% CI: 117.9%, 244.2%) | South Indian |
| Costa Rica | 11,250 (95% CI: 9,150, 13,610) | 29,200 (95% CI: 23,920, 34,470) | 17,850 (95% CI: 12,500, 23,160) | 157.1 (95% CI: 107.7%, 220.6%) | 2,260 (95% CI: 1,410, 3,230) | 8,200 (95% CI: 5,490, 10,880) | 5,770 (95% CI: 3,130, 9,120) | 256.8 (95% CI: 128.9%, 483.4%) | North Atlantic |
| Cuba | 319,660 (95% CI: 303,830, 336,070) | 422,290 (95% CI: 404,040, 440,420) | 103,110 (95% CI: 78,290, 127,720) | 32.3 (95% CI: 24.2%, 40.4%) | 55,230 (95% CI: 49,550, 60,950) | 75,210 (95% CI: 68,110, 82,040) | 20,140 (95% CI: 11,170, 28,850) | 36.5 (95% CI: 20.2%, 52.9%) | North Atlantic |
| Curacao | 2,360 (95% CI: 2,060, 2,660) | 4,390 (95% CI: 3,870, 4,920) | 2,020 (95% CI: 1,410, 2,680) | 85.5 (95% CI: 58.3%, 118.7%) | 180 (95% CI: 100, 280) | 360 (95% CI: 230, 520) | 170 (95% CI: 10, 360) | 95.1 (95% CI: 4.9%, 243.9%) | North Atlantic |
| Dominican Republic | 191,770 (95% CI: 179,010, 205,550) | 466,370 (95% CI: 435,340, 497,130) | 273,320 (95% CI: 242,750, 310,260) | 142.7 (95% CI: 122.8%, 162.4%) | 25,350 (95% CI: 21,100, 29,850) | 63,030 (95% CI: 53,260, 73,480) | 37,850 (95% CI: 26,730, 49,810) | 148.5 (95% CI: 101.2%, 210.1%) | North Atlantic |
| El Salvador | 22,580 (95% CI: 18,340, 26,990) | 34,440 (95% CI: 28,930, 40,360) | 12,020 (95% CI: 5,290, 19,970) | 53.8 (95% CI: 22.9%, 89.8%) | 3,030 (95% CI: 1,750, 4,530) | 8,430 (95% CI: 6,020, 11,170) | 5,400 (95% CI: 2,590, 8,690) | 179.2 (95% CI: 79.7%, 368.9%) | Eastern Pacific |
| Fiji | 25,020 (95% CI: 23,880, 26,230) | 42,500 (95% CI: 40,480, 44,550) | 17,450 (95% CI: 15,250, 19,790) | 69.8 (95% CI: 60.4%, 80.4%) | 6,230 (95% CI: 5,690, 6,810) | 10,970 (95% CI: 10,000, 11,960) | 4,800 (95% CI: 3,640, 5,920) | 76.6 (95% CI: 57.8%, 97.6%) | South Pacific |

| **Country or territory** | **Cat1+ tropical cyclone exposure risk** | | | | **Cat 3+ tropical cyclone exposure risk** | | | | **Basin** |
| --- | --- | --- | --- | --- | --- | --- | --- | --- | --- |
| | 1980 | 2020 | Δ 2020 and 1980 | % change | 1980 | 2020 | Δ 2020 and 1980 | % change | |
| French Polynesia | 2,050 (95% CI: 1,820, 2,280) | 3,260 (95% CI: 2,910, 3,630) | 1,230 (95% CI: 780, 1,640) | 59.9 (95% CI: 37.9%, 82.9%) | 480 (95% CI: 370, 590) | 880 (95% CI: 710, 1,080) | 410 (95% CI: 190, 630) | 84.5 (95% CI: 38.6%, 142.7%) | South Pacific |
| Guadeloupe | 10,570 (95% CI: 9,970, 11,140) | 12,550 (95% CI: 11,920, 13,260) | 2,000 (95% CI: 1,100, 2,880) | 18.8 (95% CI: 10.5%, 27.1%) | 1,820 (95% CI: 1,600, 2,070) | 2,640 (95% CI: 2,340, 2,950) | 810 (95% CI: 410, 1,200) | 44.3 (95% CI: 23.3%, 67.6%) | North Atlantic |
| Guatemala | 14,460 (95% CI: 11,730, 17,280) | 34,040 (95% CI: 27,820, 41,440) | 19,710 (95% CI: 12,820, 26,860) | 136 (95% CI: 86.4%, 196.8%) | 750 (95% CI: 450, 1,250) | 3,690 (95% CI: 2,180, 5,600) | 2,930 (95% CI: 1,360, 4,850) | 378.7 (95% CI: 155%, 826.3%) | Eastern Pacific |
| Haiti | 103,350 (95% CI: 95,710, 110,060) | 229,310 (95% CI: 215,190, 246,280) | 126,790 (95% CI: 110,090, 144,360) | 122.7 (95% CI: 104.9%, 143%) | 9,800 (95% CI: 7,930, 12,000) | 21,720 (95% CI: 17,620, 26,270) | 12,050 (95% CI: 7,150, 16,890) | 121 (95% CI: 73.1%, 187%) | North Atlantic |
| Honduras | 18,310 (95% CI: 16,110, 20,350) | 61,030 (95% CI: 54,710, 68,400) | 42,810 (95% CI: 36,090, 50,620) | 234 (95% CI: 190.5%, 287.5%) | 2,330 (95% CI: 1,730, 2,950) | 10,110 (95% CI: 7,900, 12,660) | 7,830 (95% CI: 5,230, 10,220) | 333.9 (95% CI: 214.9%, 503.5%) | North Atlantic |
| India | 2,789,670 (95% CI: 2,678,030, 2,893,370) | 5,392,050 (95% CI: 5,197,280, 5,623,210) | 2,603,080 (95% CI: 2,374,950, 2,845,800) | 93.5 (95% CI: 84.2%, 103.3%) | 440,660 (95% CI: 409,780, 472,950) | 936,380 (95% CI: 868,440, 1,007,290) | 495,410 (95% CI: 418,080, 569,750) | 112.4 (95% CI: 93.8%, 132.3%) | North Indian |
| Indonesia | 228,040 (95% CI: 177,760, 280,480) | 320,010 (95% CI: 255,630, 387,150) | 93,670 (95% CI: 16,010, 178,880) | 41.4 (95% CI: 6.3%, 83.1%) | 17,320 (95% CI: 11,420, 24,750) | 32,040 (95% CI: 21,350, 44,140) | 14,170 (95% CI: 1,770, 29,290) | 80.8 (95% CI: 10.2%, 184.2%) | South Indian |
| Iran | 750 (95% CI: 610, 890) | 1,970 (95% CI: 1,600, 2,430) | 1,250 (95% CI: 830, 1,680) | 167.7 (95% CI: 109.9%, 248%) | 150 (95% CI: 90, 220) | 430 (95% CI: 280, 600) | 280 (95% CI: 110, 460) | 184.7 (95% CI: 62.8%, 362.6%) | North Indian |
| Jamaica | 109,500 (95% CI: 102,340, 116,540) | 137,940 (95% CI: 130,200, 145,950) | 28,900 (95% CI: 18,440, 38,950) | 26.4 (95% CI: 16.9%, 35.5%) | 21,170 (95% CI: 18,260, 24,020) | 26,290 (95% CI: 23,110, 29,680) | 5,250 (95% CI: 810, 9,240) | 24.6 (95% CI: 3.7%, 44.2%) | North Atlantic |
| Japan | 6,289,860 (95% CI: | 8,544,920 (95% CI: | 2,240,760 (95% CI: | 35.6 (95% CI: 29.5%, 41.5%) | 326,310 (95% CI: | 653,970 (95% CI: | 326,400 (95% CI: | 99.9 (95% CI: 79.8%, 124.4%) | Western Pacific |

| **Country or territory** | **Cat1+ tropical cyclone exposure risk** | | | | **Cat 3+ tropical cyclone exposure risk** | | | | **Basin** |
| --- | --- | --- | --- | --- | --- | --- | --- | --- | --- |
| | 1980 | 2020 | Δ 2020 and 1980 | % change | 1980 | 2020 | Δ 2020 and 1980 | % change | |
| | 6,077,690, 6,519,190) | 8,266,930, 8,829,320) | 1,884,020, 2,596,440) | | 290,870, 361,970) | 603,030, 708,860) | 261,050, 393,630) | | |
| Laos | 570 (95% CI: 470, 670) | 2,100 (95% CI: 1,790, 2,430) | 1,530 (95% CI: 1,200, 1,860) | 267.2 (95% CI: 203.8%, 350.8%) | — | — | — | — | Western Pacific |
| Madagascar | 22,030 (95% CI: 20,230, 23,890) | 108,210 (95% CI: 99,160, 118,580) | 86,040 (95% CI: 76,310, 97,290) | 389.9 (95% CI: 340%, 450.6%) | 1,580 (95% CI: 1,280, 1,910) | 9,030 (95% CI: 7,470, 10,670) | 7,420 (95% CI: 5,930, 9,350) | 469.9 (95% CI: 346.9%, 652.9%) | South Indian |
| Malaysia | 5,540 (95% CI: 4,010, 7,270) | 14,730 (95% CI: 9,890, 20,480) | 9,140 (95% CI: 4,350, 14,900) | 168.3 (95% CI: 75.5%, 306.1%) | 340 (95% CI: 140, 700) | 940 (95% CI: 580, 1,390) | 590 (95% CI: 120, 1,090) | 169.5 (95% CI: 31.5%, 548%) | North Indian |
| Martinique | 9,900 (95% CI: 9,230, 10,580) | 8,320 (95% CI: 7,760, 8,910) | -1,590 (95% CI: -2,520, -660) | -16.1 (95% CI: -25.9%, -6.6%) | — | — | — | — | North Atlantic |
| Mauritius | 98,480 (95% CI: 94,150, 102,640) | 128,670 (95% CI: 123,360, 134,720) | 30,370 (95% CI: 23,390, 36,810) | 30.7 (95% CI: 23.6%, 37.7%) | 18,310 (95% CI: 16,480, 20,270) | 29,380 (95% CI: 26,730, 31,880) | 10,980 (95% CI: 8,060, 14,220) | 59.7 (95% CI: 43.8%, 79%) | South Indian |
| Mayotte | 780 (95% CI: 700, 850) | 5,430 (95% CI: 4,940, 5,890) | 4,680 (95% CI: 4,210, 5,160) | 599.3 (95% CI: 528.1%, 690.1%) | 140 (95% CI: 110, 180) | 1,280 (95% CI: 1,060, 1,540) | 1,140 (95% CI: 910, 1,370) | 793.3 (95% CI: 585%, 1,080%) | South Indian |
| Mexico | 792,370 (95% CI: 755,310, 833,270) | 1,829,000 (95% CI: 1,751,860, 1,905,290) | 1,035,460 (95% CI: 952,080, 1,116,920) | 130.8 (95% CI: 118.9%, 143.1%) | 110,240 (95% CI: 104,810, 116,480) | 297,250 (95% CI: 284,320, 312,770) | 187,530 (95% CI: 172,860, 203,550) | 170.2 (95% CI: 154.2%, 186.4%) | Eastern Pacific |
| Morocco | 550 (95% CI: 120, 1,360) | 3,710 (95% CI: 1,940, 6,090) | 3,020 (95% CI: 960, 5,430) | 564.1 (95% CI: 113.4%, 2,982%) | 220 (95% CI: 0, 670) | 40 (95% CI: 0, 110) | -190 (95% CI: -670, 70) | -67.6 (95% CI: -Inf%, Inf%) | North Atlantic |
| Mozambique | 39,610 (95% CI: 37,320, 41,820) | 104,130 (95% CI: 97,580, 111,000) | 64,410 (95% CI: 56,890, 71,560) | 162.8 (95% CI: 142.8%, 183.5%) | 6,560 (95% CI: 5,880, 7,370) | 16,500 (95% CI: 14,700, 18,340) | 9,920 (95% CI: 7,980, 11,910) | 150.7 (95% CI: 119%, 188.3%) | South Indian |

| **Country or territory** | **Cat1+ tropical cyclone exposure risk** | | | | **Cat 3+ tropical cyclone exposure risk** | | | | **Basin** |
|---|---|---|---|---|---|---|---|---|---|
| | 1980 | 2020 | Δ 2020 and 1980 | % change | 1980 | 2020 | Δ 2020 and 1980 | % change | |
| Burma | 102,050 (95% CI: 92,460, 112,120) | 245,850 (95% CI: 220,290, 269,420) | 143,510 (95% CI: 116,940, 170,050) | 140.9 (95% CI: 111.7%, 172.8%) | 15,170 (95% CI: 12,710, 18,150) | 41,410 (95% CI: 33,850, 50,250) | 26,320 (95% CI: 18,510, 35,060) | 174 (95% CI: 114.4%, 246.7%) | North Indian |
| New Caledonia | 8,480 (95% CI: 8,060, 8,900) | 14,500 (95% CI: 13,830, 15,220) | 6,050 (95% CI: 5,210, 6,840) | 71.2 (95% CI: 60.8%, 82%) | 1,360 (95% CI: 1,210, 1,530) | 2,540 (95% CI: 2,260, 2,830) | 1,170 (95% CI: 830, 1,510) | 86.1 (95% CI: 61.4%, 114.9%) | South Pacific |
| New Zealand | 1,860 (95% CI: 1,210, 2,610) | 7,090 (95% CI: 5,230, 9,250) | 5,160 (95% CI: 3,140, 7,320) | 276.3 (95% CI: 152.6%, 481.8%) | — | — | — | — | South Pacific |
| Nicaragua | 22,260 (95% CI: 19,590, 25,120) | 49,200 (95% CI: 43,470, 55,120) | 27,110 (95% CI: 21,370, 33,460) | 121.7 (95% CI: 94.6%, 155.9%) | 930 (95% CI: 690, 1,270) | 3,570 (95% CI: 2,700, 4,700) | 2,660 (95% CI: 1,810, 3,680) | 284.6 (95% CI: 175.5%, 460.6%) | North Atlantic |
| North Korea | 40,910 (95% CI: 34,410, 47,770) | 91,050 (95% CI: 78,520, 104,920) | 49,900 (95% CI: 34,070, 65,000) | 121.4 (95% CI: 83%, 169.9%) | 60 (95% CI: 0, 170) | 1,190 (95% CI: 220, 2,560) | 1,130 (95% CI: 190, 2,450) | 2,479.1 (95% CI: 265.9%, Inf%) | Western Pacific |
| Oman | 2,080 (95% CI: 1,810, 2,410) | 23,730 (95% CI: 20,570, 27,120) | 21,660 (95% CI: 18,610, 24,820) | 1,042.3 (95% CI: 850.1%, 1,287.6%) | 470 (95% CI: 340, 610) | 8,170 (95% CI: 6,230, 10,190) | 7,680 (95% CI: 5,930, 9,640) | 1,650.3 (95% CI: 1,138%, 2,432.6%) | North Indian |
| Pakistan | 50,350 (95% CI: 39,980, 60,340) | 155,900 (95% CI: 123,320, 189,560) | 105,430 (95% CI: 73,160, 141,460) | 208.6 (95% CI: 140.3%, 305.9%) | 3,060 (95% CI: 1,000, 5,870) | 24,740 (95% CI: 12,240, 38,560) | 21,420 (95% CI: 8,940, 35,790) | 686.4 (95% CI: 259%, 2,370.4%) | North Indian |
| Panama | 1,200 (95% CI: 660, 1,740) | 5,130 (95% CI: 3,410, 7,210) | 3,890 (95% CI: 1,960, 6,030) | 330.7 (95% CI: 149.2%, 680.2%) | — | — | — | — | North Atlantic |
| Papua New Guinea | 1,260 (95% CI: 1,050, 1,480) | 5,230 (95% CI: 4,420, 6,080) | 3,960 (95% CI: 3,100, 4,840) | 314 (95% CI: 238.8%, 419.2%) | 190 (95% CI: 110, 280) | 470 (95% CI: 230, 740) | 270 (95% CI: 30, 560) | 150.6 (95% CI: 17.6%, 369.4%) | South Pacific |
| Philippines | 4,761,690 (95% CI: 4,625,960, 4,892,360) | 12,055,350 (95% CI: 11,713,710, 12,382,920) | 7,299,490 (95% CI: 6,936,610, 7,647,880) | 153.5 (95% CI: 144.7%, 162.5%) | 879,710 (95% CI: 827,370, 933,060) | 2,508,850 (95% CI: 2,378,570, 2,648,540) | 1,624,710 (95% CI: 1,485,130, 1,766,740) | 184.6 (95% CI: 165.6%, 205.8%) | Western Pacific |

| **Country or territory** | **Cat1+ tropical cyclone exposure risk** | | | | **Cat 3+ tropical cyclone exposure risk** | | | | **Basin** |
| --- | --- | --- | --- | --- | --- | --- | --- | --- | --- |
| | 1980 | 2020 | Δ 2020 and 1980 | % change | 1980 | 2020 | Δ 2020 and 1980 | % change | |
| Portugal | 3,970 (95% CI: 2,500, 5,760) | 9,650 (95% CI: 6,640, 12,890) | 5,770 (95% CI: 2,410, 9,290) | 144.9 (95% CI: 58.1%, 286.5%) | 0 (95% CI: 0, 0) | 250 (95% CI: 0, 740) | 250 (95% CI: 0, 740) | Inf (95% CI: Inf%, Inf%) | North Atlantic |
| Puerto Rico | 105,460 (95% CI: 99,860, 111,530) | 132,630 (95% CI: 125,380, 140,350) | 26,950 (95% CI: 17,370, 36,210) | 25.4 (95% CI: 16.4%, 34.5%) | 17,550 (95% CI: 15,510, 19,820) | 24,890 (95% CI: 21,930, 27,870) | 7,270 (95% CI: 3,470, 11,140) | 41.3 (95% CI: 19.7%, 64.8%) | North Atlantic |
| Russia | 1,330 (95% CI: 810, 1,870) | 1,830 (95% CI: 1,320, 2,410) | 490 (95% CI: -270, 1,230) | 36.6 (95% CI: -22.8%, 109.5%) | — | — | — | — | Western Pacific |
| Réunion | 38,490 (95% CI: 36,800, 40,260) | 65,200 (95% CI: 62,410, 68,080) | 26,590 (95% CI: 23,150, 30,250) | 69.2 (95% CI: 59.9%, 79%) | 8,010 (95% CI: 7,220, 8,810) | 15,060 (95% CI: 13,740, 16,490) | 7,100 (95% CI: 5,480, 8,740) | 88.3 (95% CI: 66.7%, 110.7%) | South Indian |
| Senegal | 120 (95% CI: 0, 460) | 0 (95% CI: 0, 0) | -120 (95% CI: -350, 0) | -100 (95% CI: -Inf%, 0%) | — | — | — | — | North Atlantic |
| Singapore | 26,780 (95% CI: 21,470, 31,980) | 71,090 (95% CI: 57,270, 86,740) | 44,510 (95% CI: 29,590, 59,850) | 165.5 (95% CI: 108.1%, 239.6%) | 7,410 (95% CI: 4,630, 10,520) | 18,210 (95% CI: 11,720, 26,130) | 11,090 (95% CI: 3,910, 18,810) | 152.7 (95% CI: 51.4%, 314%) | North Indian |
| Solomon Is | 410 (95% CI: 360, 470) | 2,170 (95% CI: 1,850, 2,470) | 1,770 (95% CI: 1,450, 2,050) | 427.5 (95% CI: 338.5%, 532.4%) | 50 (95% CI: 30, 70) | 330 (95% CI: 220, 450) | 290 (95% CI: 170, 400) | 600.9 (95% CI: 314.6%, 1,082.7%) | South Pacific |
| Somalia | 1,200 (95% CI: 950, 1,480) | 2,270 (95% CI: 1,760, 2,890) | 1,080 (95% CI: 490, 1,760) | 90.7 (95% CI: 40.4%, 152.5%) | — | — | — | — | North Indian |
| South Africa | 860 (95% CI: 270, 1,570) | 2,000 (95% CI: 670, 3,690) | 1,040 (95% CI: -470, 2,850) | 122 (95% CI: -71.7%, 529.9%) | 130 (95% CI: 0, 380) | 0 (95% CI: 0, 0) | -130 (95% CI: -510, 0) | -100 (95% CI: -Inf%, 0%) | South Indian |
| South Korea | 554,970 (95% CI: 518,690, 595,820) | 1,108,940 (95% CI: | 553,270 (95% CI: 472,750, 631,500) | 99.9 (95% CI: 84%, 116.2%) | 10,040 (95% CI: 6,500, 14,990) | 35,440 (95% CI: 27,350, 44,760) | 24,810 (95% CI: 15,240, 35,150) | 248.5 (95% CI: 133.3%, 431.1%) | Western Pacific |

| **Country or territory** | **Cat1+ tropical cyclone exposure risk** | | | | **Cat 3+ tropical cyclone exposure risk** | | | | **Basin** |
| --- | --- | --- | --- | --- | --- | --- | --- | --- | --- |
| | 1980 | 2020 | Δ 2020 and 1980 | % change | 1980 | 2020 | Δ 2020 and 1980 | % change | |
| | | 1,034,810, 1,179,050) | | | | | | | |
| Spain | 170 (95% CI: 20, 370) | 1,040 (95% CI: 600, 1,590) | 870 (95% CI: 390, 1,450) | 512.7 (95% CI: 181.9%, 3,971.3%) | — | — | — | — | North Atlantic |
| Sri Lanka | 57,280 (95% CI: 49,430, 66,890) | 103,840 (95% CI: 91,100, 119,770) | 46,910 (95% CI: 31,350, 63,750) | 81.5 (95% CI: 51.3%, 116.8%) | 8,430 (95% CI: 5,760, 11,460) | 16,700 (95% CI: 12,170, 22,420) | 8,530 (95% CI: 2,620, 14,970) | 99 (95% CI: 29.9%, 193.7%) | North Indian |
| Taiwan | 5,004,730 (95% CI: 4,890,790, 5,125,530) | 7,969,920 (95% CI: 7,782,820, 8,158,530) | 2,963,780 (95% CI: 2,738,310, 3,182,830) | 59.2 (95% CI: 54.6%, 64%) | 710,800 (95% CI: 675,430, 747,230) | 1,345,140 (95% CI: 1,285,290, 1,407,740) | 633,970 (95% CI: 560,330, 705,180) | 89.2 (95% CI: 77.8%, 100.8%) | Western Pacific |
| Tanzania | 480 (95% CI: 210, 900) | 2,980 (95% CI: 1,010, 5,700) | 2,490 (95% CI: 330, 5,470) | 521.3 (95% CI: 62.7%, 1,743.1%) | — | — | — | — | South Indian |
| Thailand | 3,560 (95% CI: 2,010, 5,800) | 23,320 (95% CI: 14,410, 33,800) | 19,620 (95% CI: 10,160, 30,610) | 556.9 (95% CI: 254.7%, 1,203.5%) | 0 (95% CI: 0, 0) | 180 (95% CI: 0, 530) | 180 (95% CI: 0, 530) | Inf (95% CI: Inf%, Inf%) | Western Pacific |
| Timor-Leste | 630 (95% CI: 490, 790) | 2,350 (95% CI: 1,830, 2,940) | 1,740 (95% CI: 1,180, 2,300) | 269.7 (95% CI: 174.4%, 403.6%) | — | — | — | — | South Indian |
| Trinidad and Tobago | 5,670 (95% CI: 4,600, 6,830) | 8,000 (95% CI: 6,610, 9,420) | 2,380 (95% CI: 520, 4,190) | 42 (95% CI: 8.8%, 75.7%) | 210 (95% CI: 60, 420) | 370 (95% CI: 160, 640) | 160 (95% CI: -120, 470) | 73.7 (95% CI: -67.6%, 406.3%) | North Atlantic |
| United Arab Emirates | 1,600 (95% CI: 1,080, 2,240) | 13,990 (95% CI: 9,400, 19,570) | 12,380 (95% CI: 7,590, 17,560) | 772.5 (95% CI: 413.7%, 1,295.3%) | 170 (95% CI: 40, 380) | 1,050 (95% CI: 390, 2,010) | 860 (95% CI: 210, 1,800) | 512 (95% CI: 92%, 2,213.6%) | North Indian |

| **Country or territory** | **Cat1+ tropical cyclone exposure risk** | | | | **Cat 3+ tropical cyclone exposure risk** | | | | **Basin** |
| --- | --- | --- | --- | --- | --- | --- | --- | --- | --- |
| | 1980 | 2020 | Δ 2020 and 1980 | % change | 1980 | 2020 | Δ 2020 and 1980 | % change | |
| United States | 836,390 (95% CI: 801,500, 872,060) | 1,750,880 (95% CI: 1,689,150, 1,816,820) | 914,650 (95% CI: 844,750, 987,250) | 109.2 (95% CI: 99.7%, 119.7%) | 120,790 (95% CI: 113,760, 128,710) | 293,950 (95% CI: 276,610, 313,580) | 172,880 (95% CI: 152,160, 193,500) | 142.6 (95% CI: 123.7%, 163.3%) | North Atlantic |
| Venezuela | 17,160 (95% CI: 12,460, 22,170) | 39,270 (95% CI: 30,020, 50,100) | 21,880 (95% CI: 11,670, 33,830) | 128.8 (95% CI: 64.9%, 215.1%) | 320 (95% CI: 80, 710) | 860 (95% CI: 330, 1,680) | 530 (95% CI: -110, 1,400) | 161.3 (95% CI: -35.7%, 764.9%) | North Atlantic |
| Vietnam | 1,356,310 (95% CI: 1,306,110, 1,405,990) | 2,595,060 (95% CI: 2,504,620, 2,688,830) | 1,235,820 (95% CI: 1,134,070, 1,338,380) | 91.3 (95% CI: 82.8%, 99.8%) | 192,910 (95% CI: 178,700, 206,360) | 356,630 (95% CI: 331,810, 382,860) | 164,170 (95% CI: 135,600, 194,310) | 85.5 (95% CI: 68.7%, 101%) | Western Pacific |
| Yemen | 790 (95% CI: 530, 1,100) | 3,960 (95% CI: 2,830, 5,240) | 3,150 (95% CI: 1,920, 4,540) | 401.1 (95% CI: 224.2%, 672.3%) | — | — | — | — | North Indian |

**Extended Data Table 4.** Linear regression output evaluating the contribution of population-attributable change in average annual exposure risk to climate-attributable change in exposure risk among cities exposed to tropical cyclones.

| Population-attributable percent increase | Cat1+ (95% CrI) | Cat3+ (95% CrI) | Cat5+ (95% CrI) | Cat1+: Cat3+ Exposure ratio | Cat1+: Cat5+ Exposure ratio |
|---|---|---|---|---|---|
| All basins | 4.6 (4.6,4.6) | 4.3 (4.3,4.3) | 1.8 (1.8,1.8) | 1.1 | 2.6 |
| North Indian | 18.3 (18.3,18.3) | 0.8 (0.8,0.8) | 1.2 (1.2,1.2) | 22.3 | 15 |
| North Atlantic | 5.3 (5.3,5.3) | 3.8 (3.8,3.8) | 1.2 (1.2,1.2) | 1.4 | 4.5 |
| Eastern Pacific | 1.6 (1.6,1.6) | -0.6 (-0.6,-0.6) | -0.1 (-0.1,-0.1) | -2.7 | -28 |
| Western Pacific | 3.7 (3.7,3.7) | 4 (4,4) | 1.9 (1.9,1.9) | 0.9 | 1.9 |
| South Pacific | 0.3 (0.3,0.3) | -0.5 (-0.6,-0.5) | 1.6 (1.6,1.6) | -0.6 | 0.2 |
| South Indian | 0.8 (0.8,0.8) | 0.9 (0.9,0.9) | 0.2 (0.2,0.2) | 0.8 | 4.9 |

**Extended Data Table 5.** Number of cities with overall increased tropical cyclone exposure risk categorized by specific city-level drivers and country-level specific drivers of average annual risk of exposure to Cat1+ tropical cyclones.

| | **Drivers of city-level increased exposure risk** | | | | | |
|---|---|---|---|---|---|---|
| **Drivers of country-level change in exposure risk** | Climate-attributable + population-attributable increase | Climate-attributable increase | Climate-attributable increase + population-attributable decrease | Population-attributable increase + climate-attributable decrease | Population-attributable increase | Population-attributable decrease |
| Climate-attributable + population-attributable increase | 492 | 1 | 22 | 0 | 432 | 1 |
| Climate-attributable increase + population-attributable decrease | 1 | 0 | 2 | 0 | 0 | 0 |
| Population-attributable increase | 41 | 0 | 0 | 2 | 1,219 | 0 |

**Extended Data Table 6.** Number of cities with overall increased tropical cyclone exposure risk categorized by specific city-level drivers and country-level specific drivers of average annual risk of exposure to Cat3+ tropical cyclones.

| | **Drivers of city-level increased exposure risk** | | | |
| --- | --- | --- | --- | --- |
| **Drivers of country-level increased exposure risk** | Climate-attributable + population-attributable increase | Climate-attributable increase | Climate-attributable increase + population-attributable decrease | Population-attributable increase |
| Climate-attributable + population-attributable increase | 353 | 2 | 32 | 529 |
| Population-attributable increase | 24 | 0 | 0 | 233 |

**Extended Data Table 7.** Average annual exposure risk to Cat1+ tropical cyclones in 1980 and 2020 among ten most-exposed cities in North America.

| **City** | **Cat1+ tropical cyclone average annual risk of exposure** | | | |
| --- | --- | --- | --- | --- |
| | 1980 | 2020 | Δ 2020 and 1980 | % change |
| **All North America** | **2,622,460 (95% CI: 2,561,760, 2,684,610)** | **5,317,260 (95% CI: 5,212,360, 5,433,480)** | **2,695,600 (95% CI: 2,558,610, 2,827,690)** | **102.7% (95% CI: 97.5%, 108.3%)** |
| Miami, US | 170,030 (95% CI: 157,150, 182,290) | 396,560 (95% CI: 369,900, 426,290) | 225,430 (95% CI: 197,840, 256,020) | 132.7% (95% CI: 113.9%, 153%) |
| Houston, US | 124,720 (95% CI: 114,880, 135,410) | 326,480 (95% CI: 302,110, 352,050) | 202,770 (95% CI: 176,450, 230,440) | 163.0% (95% CI: 137.8%, 189.9%) |
| Santo Domingo, DR | 108,150 (95% CI: 99,680, 116,960) | 295,010 (95% CI: 273,430, 315,830) | 186,330 (95% CI: 163,650, 209,790) | 172.4% (95% CI: 147.7%, 198.2%) |
| Havana, CU | 162,910 (95% CI: 152,830, 172,720) | 205,690 (95% CI: 193,410, 217,590) | 42,340 (95% CI: 25,990, 59,060) | 26.0% (95% CI: 15.7%, 36.5%) |
| Guadalajara, MX | 108,220 (95% CI: 98,440, 117,850) | 183,620 (95% CI: 167,120, 199,950) | 75,780 (95% CI: 57,230, 94,190) | 69.9 (95% CI: 52%, 88.9%) |
| Mexico City, MX | 104,630 (95% CI: 82,670, 128,320) | 157,850 (95% CI: 129,400, 190,320) | 53,460 (95% CI: 16,880, 90,620) | 51.1 (95% CI: 16.8%, 90.6%) |
| Tampa, US | 73,000 (95% CI: 67,040, 79,080) | 154,000 (95% CI: 141,990, 166,170) | 80,960 (95% CI: 66,770, 94,970) | 110.8 (95% CI: 91.4%, 131.9%) |
| San Juan, PR | 73,470 (95% CI: 69,560, 77,600) | 108,900 (95% CI: 103,420, 114,900) | 35,170 (95% CI: 28,610, 42,730) | 47.9 (95% CI: 38.2%, 58.9%) |
| Orlando, US | 23,800 (95% CI: 21,800, 25,790) | 100,530 (95% CI: 92,720, 108,180) | 76,630 (95% CI: 68,660, 85,150) | 321.6 (95% CI: 281.3%, 369.7%) |
| Port-au-Prince, HT | 60,370 (95% CI: 55,650, 65,710) | 96,680 (95% CI: 88,770, 104,720) | 36,060 (95% CI: 26,410, 46,020) | 59.7 (95% CI: 43.7%, 77.4%) |
| Acapulco, MX | 26,620 (95% CI: 25,140, 28,120) | 85,850 (95% CI: 81,040, 90,770) | 59,250 (95% CI: 54,430, 64,350) | 222.4 (95% CI: 200.2%, 246.2%) |
| Cancún, MX | 5,260 (95% CI: 4,960, 5,570) | 74,150 (95% CI: 70,170, 78,400) | 68,770 (95% CI: 64,710, 73,190) | 1,306 (95% CI: 1,202%, 1,423%) |
| La Paz, MX | 17,900 (95% CI: 17,130, 18,750) | 65,640 (95% CI: 63,010, 68,340) | 47,630 (95% CI: 44,800, 50,790) | 266.1 (95% CI: 245.4%, 287.9%) |
| Cabo San Lucas, MX | 8,820 (95% CI: 8,470, 9,150) | 63,740 (95% CI: 61,500, 65,910) | 54,900 (95% CI: 52,450, 57,310) | 623.1 (95% CI: 585.4%, 658.9%) |
| Colima, MX | 13,500 (95% CI: 12,870, 14,090) | 53,090 (95% CI: 50,720, 55,590) | 39,490 (95% CI: 37,100, 42,090) | 293.2 (95% CI: 271.3%, 317.6%) |

**Extended Data Table 8.** Average annual exposure risk to Cat3+ tropical cyclones in 1980 and 2020 among ten most-exposed cities in North America.

| **City** | **Cat3+ tropical cyclone average annual risk of exposure** | | | |
| --- | --- | --- | --- | --- |
| | 1980 | 2020 | Δ 2020 and 1980 | % change |
| **All North America** | **376,640 (95% CI: 363,060, 391,600)** | **850,890 (95% CI: 821,150, 883,260)** | **474,810 (95% CI: 441,710, 505,370)** | **126.2% (95% CI: 115.9%, 135.7%)** |
| Miami, US | 24,750 (95% CI: 20,830, 29,530) | 63,350 (95% CI: 54,550, 73,060) | 38,630 (95% CI: 28,500, 49,000) | 156.3 (95% CI: 111%, 208.5%) |
| Houston, US | 18,680 (95% CI: 15,000, 22,240) | 60,320 (95% CI: 49,900, 70,110) | 41,430 (95% CI: 30,810, 51,920) | 223 (95% CI: 156.7%, 304.3%) |
| Santo Domingo, DR | 16,250 (95% CI: 12,960, 19,350) | 43,780 (95% CI: 35,270, 51,870) | 27,180 (95% CI: 18,850, 36,470) | 167.6 (95% CI: 110.5%, 237.6%) |
| Havana, CU | 30,860 (95% CI: 26,320, 35,500) | 38,950 (95% CI: 33,510, 44,510) | 8,020 (95% CI: 1,600, 14,990) | 26.2 (95% CI: 5.1%, 50.2%) |
| Tampa, US | 11,920 (95% CI: 9,800, 14,410) | 30,590 (95% CI: 25,910, 35,900) | 18,650 (95% CI: 13,130, 24,270) | 155.7 (95% CI: 105.6%, 215.7%) |
| Acapulco, MX | 6,070 (95% CI: 5,360, 6,760) | 20,760 (95% CI: 18,530, 23,070) | 14,420 (95% CI: 12,210, 16,890) | 238.4 (95% CI: 193%, 289.7%) |
| San Juan, PR | 12,880 (95% CI: 11,180, 14,500) | 20,610 (95% CI: 18,020, 23,460) | 7,730 (95% CI: 4,750, 10,780) | 60 (95% CI: 37.2%, 87.2%) |
| Cancún, MX | 1,130 (95% CI: 990, 1,260) | 18,740 (95% CI: 16,720, 20,820) | 17,650 (95% CI: 15,690, 19,720) | 1,564.4 (95% CI: 1,315.1%, 1,862.7%) |
| Orlando, US | 3,480 (95% CI: 2,730, 4,270) | 17,080 (95% CI: 14,330, 20,050) | 13,470 (95% CI: 10,290, 16,780) | 388.1 (95% CI: 276%, 534.2%) |
| Cabo San Lucas, MX | 2,050 (95% CI: 1,890, 2,220) | 15,600 (95% CI: 14,430, 16,730) | 13,610 (95% CI: 12,350, 14,760) | 663.3 (95% CI: 588.9%, 741.6%) |
| Veracruz, MX | 5,900 (95% CI: 5,050, 6,830) | 12,960 (95% CI: 11,200, 14,840) | 7,060 (95% CI: 5,180, 9,000) | 119.5 (95% CI: 85.3%, 159.2%) |
| Manzanillo, MX | 3,310 (95% CI: 3,060, 3,580) | 12,100 (95% CI: 11,180, 12,980) | 8,800 (95% CI: 7,850, 9,760) | 265.4 (95% CI: 232%, 305.1%) |
| La Paz, MX | 3,290 (95% CI: 2,950, 3,610) | 11,650 (95% CI: 10,590, 12,920) | 8,360 (95% CI: 7,190, 9,600) | 255.5 (95% CI: 214.7%, 302%) |
| Colima, MX | 2,340 (95% CI: 2,100, 2,590) | 9,860 (95% CI: 8,880, 10,890) | 7,530 (95% CI: 6,500, 8,610) | 321.8 (95% CI: 270.6%, 385.8%) |
| San José del Cabo, MX | 1,260 (95% CI: 1,170, 1,350) | 9,770 (95% CI: 9,030, 10,510) | 8,500 (95% CI: 7,840, 9,290) | 674 (95% CI: 602.8%, 758.1%) |

**Extended Data Table 9**. Average annual exposure risk to Cat5+ tropical cyclones in cities globally and by basin.

| **Basin** | **Cat1+ tropical cyclone exposure** | | | |
| --- | --- | --- | --- | --- |
| | 1980 | 2020 | Δ 2020 and 1980 | % change |
| Global | 50,160 (95% CI: 42,870, 57,920) | 248,130 (95% CI: 221,860, 276,430) | 198,050 (95% CI: 171,630, 229,920) | 395.6 (95% CI: 321.2%, 490.3%) |
| Eastern Pacific | 5,990 (95% CI: 5,270, 6,730) | 23,220 (95% CI: 20,860, 25,480) | 17,240 (95% CI: 15,020, 19,790) | 288.4 (95% CI: 238.7%, 345.1%) |
| North Atlantic | 7,190 (95% CI: 5,630, 8,970) | 28,140 (95% CI: 24,160, 32,770) | 21,100 (95% CI: 16,320, 25,980) | 290.1 (95% CI: 215.4%, 404.7%) |
| North Indian | 14,410 (95% CI: 10,640, 18,960) | 65,110 (95% CI: 51,480, 80,370) | 50,690 (95% CI: 36,290, 66,660) | 349.3 (95% CI: 230.7%, 540.8%) |
| South Indian | 860 (95% CI: 520, 1,310) | 3,290 (95% CI: 2,340, 4,420) | 2,480 (95% CI: 1,480, 3,620) | 287.8 (95% CI: 151.6%, 534.3%) |
| South Pacific | 460 (95% CI: 310, 620) | 1,020 (95% CI: 740, 1,340) | 570 (95% CI: 240, 920) | 123.3 (95% CI: 48%, 227.4%) |
| Western Pacific | 20,520 (95% CI: 14,820, 28,140) | 126,580 (95% CI: 102,970, 150,820) | 105,830 (95% CI: 81,620, 129,460) | 510.4 (95% CI: 343.7%, 769.2%) |

# References

1. Federal Reserve Bank of St. Louis. Resident Population in Orleans Parish, LA (LAORLE0POP).